\documentclass[11pt]{article}

\usepackage[margin=1in]{geometry}
\usepackage{graphicx}
\usepackage{amsmath,amssymb}
\usepackage{booktabs}
\usepackage{longtable}
\usepackage{array}
\usepackage{tabularx}
\usepackage[super,sort&compress,comma]{natbib}
\usepackage{hyperref}
\usepackage{xcolor}
\usepackage{enumitem}
\usepackage{caption}
\usepackage{subcaption}
\usepackage{microtype}
\usepackage{placeins}
\usepackage{authblk}

\title{Historical steel use shapes the geography of future scrap availability}

\author[1]{Daekyung Lee}
\author[1,2,3]{Juri Haumer}
\author[2]{Johannes Stangl}
\author[1,2,4]{Peter Klimek\thanks{Corresponding author: \texttt{peter.klimek@ascii.ac.at}}}

\affil[1]{Supply Chain Intelligence Institute Austria (ASCII), Vienna, Austria}
\affil[2]{Complexity Science Hub (CSH), Vienna, Austria}
\affil[3]{TU Wien, Vienna, Austria}
\affil[4]{Medical University of Vienna, Center for Medical Data Science, Vienna, Austria}

\date{}

\begin{document}
\maketitle
\begin{abstract}
To cut greenhouse gas emissions, steelmakers worldwide are expanding electric arc furnace (EAF) capacity. This links two processes operating on different timescales: new capacity follows current investment, whereas scrap availability reflects steel used years to decades earlier. Here, we develop a forecasting model that infers national scrap generation dynamics from historical steel production and use. Backtests for 2020 to 2024 yield weighted absolute percentage errors of at most 20\% in 26 of 31 countries, representing 92\% of modeled scrap generation in 2024. Under planned capacity expansion, projected scrap supply and requirements are roughly balanced in aggregate in 2035 but diverge strongly by country, with a domestic shortage of 25.3 Mt in Türkiye. Trade reallocation and greater effective recovery can narrow these gaps, but the required adjustments vary widely across countries, while copper contamination complicates sourcing. These findings call for policies that align capacity expansion with future scrap availability and facilitate access to suitable material.
\end{abstract}


\section{Introduction}

Steel production is a major source of industrial greenhouse gas emissions, and reducing these emissions requires changes in both production technology and material use \citep{Milford2013,Watari2023}. Electric arc furnace (EAF) steelmaking can use large shares of recycled steel and is therefore central to many lower carbon steel pathways \citep{Wu2025,WatariMcLellan2024,Raabe2024}. As scrap intensive capacity expands, however, the transition changes not only the energy basis of steel production but also the geography of its material requirements\citep{WatariGiurcoCullen2023,Xylia2018,Lee2026}.

Installed steelmaking capacity can be changed through investment within years, but much of the secondary steel resource is governed by far longer timescales. We distinguish two broad sources of steel scrap. Production and fabrication generate prompt scrap, which becomes available in the short term but represents only a fraction of the steel produced and processed, limiting its contribution to expanding scrap-based steelmaking\citep{Xylia2018,Dworak2021}. Old scrap, a major source of secondary steel, becomes available only after steel embodied in buildings, vehicles, machinery, infrastructure, and other products leaves the in-use stock, often decades after it entered use \citep{PauliukStocks2013,Xylia2018,HundtPothen2025}. Scrap availability therefore reflects current industrial activity together with the delayed consequences of earlier steel use, a timing structure that is characteristic of long-lived metal stocks more generally \citep{CharpentierPoncelet2022}. Because countries industrialized at different times and accumulated different steel stocks, the geography of scrap release can evolve more slowly than the geography of new steelmaking capacity \citep{Muller2011,PauliukStocks2013,WatariGiurcoCullen2023}. International trade can redistribute available scrap, but it cannot create material that has not yet entered the secondary resource system \citep{Pauliuk2017,OECDScrap2024}.

Dynamic material flow analysis has established the importance of in-use stocks and product lifetimes for long-term steel demand and scrap availability \citep{Muller2014,Hatayama2010,Pauliuk2012,Pauliuk2013}. These studies showed that stock maturation can substantially increase secondary steel supply and alter the balance between primary and secondary production. Conventional stock models typically estimate future scrap generation by combining historical steel use across product categories with assumed lifetime distributions\citep{Muller2014,Xylia2018}. Although physically informative, these models rely on detailed information on product allocation and lifetimes that is not consistently available across countries or over long periods \citep{Hatayama2010,Dworak2021,Kermeli2022,HundtPothen2025}. Where such records are scarce, these models must rely on additional assumptions about product allocation and lifetimes\citep{PauliukStocks2013,WatariFishman2025}. More recent work has also demonstrated that scrap quality, recycling infrastructure, and international trade can impose additional constraints on circular steel production\citep{OECDScrap2024,OECDCircular2024,Gao2025,Gao2026,Watari2025}. In particular, residual elements such as copper are difficult to remove during conventional steelmaking and can accumulate through repeated recycling, limiting the suitability of scrap for steel grades with strict composition requirements\citep{Daehn2017,Dworak2021,Dworak2022,Watari2023}.

Taken together, these studies highlight the need for a consistent empirical basis for assessing future scrap availability across countries and determining whether it can meet projected steelmaking requirements.

Here, we develop a forecasting framework for national scrap availability using historical steel production, use, and trade data from worldsteel and BACI, together with announced steelmaking capacity by production route from Global Energy Monitor\citep{Worldsteel2025,GaulierZignago2010,GlobalEnergyMonitor2026}. Rather than specifying product allocation and lifetime distributions for individual countries, we infer effective scrap release dynamics from historical steel accounts and evaluate the resulting forecasts using temporal holdouts. We then project national scrap generation and requirements through 2035 to identify potential domestic shortages and surpluses. Finally, we examine how greater effective recovery and trade reallocation could address these imbalances and assess indicative copper exposure under the projected trade patterns.

\section{Methods}

\subsection{Historical steel and scrap accounts}

National steel accounts through 2024 are constructed primarily from World Steel Association statistical yearbooks and historical tables \citep{Worldsteel2025}, supplemented by external foundry statistics and BACI trade data \citep{GaulierZignago2010}. These sources provide historical data on steel production, material inputs, steel use, and trade.

To construct a historical series of scrap use, we combine earlier values reported by Worldsteel with estimates for more recent years. Since direct reports in our dataset end in 1998, we extend the series through 2024 using an integrated Fe balance covering crude steel production and iron casting. Scrap use is estimated by subtracting the Fe supplied by domestically available pig iron and direct reduced iron (DRI) from the total Fe input required. Short gaps between the two series are bridged by interpolating the ratio of scrap use to crude steel production.

Domestic scrap generation is then reconstructed from this harmonized scrap use series and national scrap trade:
\begin{equation}
G_{i,t}=S_{i,t}+E_{i,t}-I_{i,t},
\label{eq:generation}
\end{equation}
where $S_{i,t}$ is domestic scrap use and $E_{i,t}$ and $I_{i,t}$ are scrap exports and imports for country $i$ in year $t$. Worldsteel trade statistics are preferred, supplemented by BACI data (HS 7204) where necessary. For historical regional aggregation only, isolated remaining gaps in scrap use are filled by averaging the adjacent annual values, and generation is reconstructed using Eq.~\ref{eq:generation}. These additional estimates are excluded from model fitting and validation. To characterize historical steel entering domestic use, we use true steel use, $T_{i,t}$, which accounts for indirect trade embodied in manufactured products \citep{Worldsteel2025}. Missing early steel use histories are extrapolated back to 1955 from the earliest available estimates. Detailed reconstruction procedures and data quality checks are described in the Supplementary Methods.

\subsection{Effective release model and validation}

Scrap generation is modeled as the sum of scrap associated with current steel production and the delayed release of steel previously entering domestic use,
\begin{equation}
G_{i,t}=\alpha_iQ_{i,t}+\sum_{\tau=0}^{35}T_{i,t-\tau}R_{i,\tau}+\varepsilon_{i,t},
\label{eq:model}
\end{equation}
where $Q_{i,t}$ is crude steel production, $\alpha_i$ is the coefficient relating current production to scrap generation, $R_{i,\tau}$ is the country specific effective release kernel at lag $\tau$, and $\varepsilon_{i,t}$ is the model residual.

The release kernel is represented as a nonnegative combination of up to five normalized lognormal functions,
\begin{equation}
R_{i,\tau}=\sum_{k=1}^{K_i}\beta_{i,k}H_{i,k}(\tau),
\label{eq:kernel}
\end{equation}
with $0\leq\alpha_i\leq0.5$, $\beta_{i,k}\geq0$, and $\sum_k\beta_{i,k}\leq1$. The kernel shapes and weights are fitted to reproduce historical scrap generation, while the number of active modes is selected to balance predictive performance against model complexity. Full optimization and model selection procedures are given in the Supplementary Methods. Since each basis function $H_{i,k}$ is normalized, the total mass of the release kernel is
\begin{equation}
\rho_i=\sum_{\tau}R_{i,\tau}=\sum_k\beta_{i,k},
\label{eq:recovery}
\end{equation}
with $0\leq\rho_i\leq1$. We refer to $\rho_i$ as the model-inferred effective recovery rate. It controls the overall magnitude of delayed scrap release, while the relative weights of the retained modes determine its timing. Thus, $\rho_i$ is an aggregate parameter of the release model rather than an observed collection or end-of-life recycling rate.

Forecast performance is evaluated chronologically. Release structure is selected from training performance at the first forecast origin and earlier validation errors at subsequent origins. The final out-of-sample test uses models fitted through 2019 to predict 2020 to 2024. Conditional forecasts use realized steel production and true steel use to test the inferred release relationship, whereas end-to-end forecasts replace both with the forecasting rules described below. Both tests evaluate direct model predictions, denoted by $\widetilde G_{i,t}$. Forecast error is measured by the weighted absolute percentage error (WAPE), $\mathrm{WAPE}=\sum_{t\in\mathcal V_i}|G_{i,t}-\widetilde G_{i,t}|/\sum_{t\in\mathcal V_i}|G_{i,t}|$, where $\mathcal V_i$ contains years with comparable generation estimates and predictions. The forecasting domain contains countries for which both conditional and end-to-end WAPE are at or below 20\% in the 2020--2024 test, yielding 26 retained countries out of the 31 countries evaluated. Because this domain is selected using the final test period, the reported pooled error characterizes performance within the selected countries rather than the full modeling domain. After validation and release structure selection, these country models are refitted using all available data through 2024 for the future projections.

\subsection{Future scrap generation and requirements}

For 2025 to 2035, we project crude steel production from announced changes in EAF and basic oxygen furnace (BOF) capacity \citep{GlobalEnergyMonitor2026},
\begin{equation}
\begin{aligned}
\widehat Q^r_{i,t}
&=\max\left[
0,Q^r_{i,o}
+u^r_{i,o}(C^r_{i,t}-C^r_{i,o})
\right],\qquad r\in\{E,B\},\\
\widehat Q_{i,t}
&=\widehat Q^E_{i,t}
+\widehat Q^B_{i,t}
+Q^{\mathrm{other}}_{i,o}.
\end{aligned}
\label{eq:qforecast}
\end{equation}
Here $o=2024$, $C^E$ and $C^B$ denote capacities in the EAF and BOF groups, including induction and open hearth furnaces, respectively. The route production levels at the origin are reconciled with total production, and $Q^{\mathrm{other}}_{i,o}=Q_{i,o}-Q^E_{i,o}-Q^B_{i,o}$ is held constant. For each country and route, recent utilization is calculated over 2020 to 2024 as total route production divided by total route capacity over the same period,
\begin{equation}
u^E_{i,o}
=
\frac{\sum_{t=2020}^{2024}Q^E_{i,t}}
{\sum_{t=2020}^{2024}C^E_{i,t}},
\qquad
u^B_{i,o}
=
\frac{\sum_{t=2020}^{2024}Q^B_{i,t}}
{\sum_{t=2020}^{2024}C^B_{i,t}}.
\label{eq:utilization}
\end{equation}
The sums use available valid country-year observations within this period. Projecting each route from its production level at the origin and imposing nonnegativity before aggregation preserves consistency between total and route production. Where announced capacity data end before 2035, the latest available capacity is held constant.

Using the same anchoring principle, future true steel use is projected from its reconstructed 2024 level according to changes in crude steel production,
\begin{equation}
\widehat T_{i,t}
=\max\left[T_{i,o}+r_{i,o}(\widehat Q_{i,t}-Q_{i,o}),0\right],
\label{eq:tsuforecast}
\end{equation}
where the recent relationship between true steel use and crude steel production is calculated as
\begin{equation}
r_{i,o}=
\frac{\sum_{t=2020}^{2024}T_{i,t}}
{\sum_{t=2020}^{2024}Q_{i,t}},
\label{eq:tsuratio}
\end{equation}
using available valid observations over 2020 to 2024.

Following the chronological validation and release-structure selection described above, we refit each retained country model using all available data through 2024. Substituting projected production and true steel use into the fitted release model gives the model-implied generation $\widetilde G_{i,t}$. To maintain continuity with the reconstructed scrap series, the future trajectory is anchored to reconstructed generation in 2024,
\begin{equation}
\widehat G_{i,t}
=\max\left[0,G_{i,o}
+\left(\widetilde G_{i,t}-\widetilde G_{i,o}\right)\right].
\label{eq:anchor}
\end{equation}
This adjustment changes only the forecast level at the transition from historical observations to projections and preserves the model implied change after 2024, subject to nonnegativity. For the sensitivity analysis, projected true steel use from 2025 onward is multiplied by 0.9 and 1.1 when calculating the delayed release term; historical true steel use and the production associated component are left unchanged.

Using the same projected EAF and BOF production paths, we estimate future scrap requirements from their historical scrap use intensities\citep{HundtPothen2025}. Common route coefficients, $\lambda_E$ and $\lambda_B$, are fitted by nonnegative least squares using the harmonized scrap use series and corresponding EAF and BOF production data through 2024. For each country, we account for persistent differences in scrap use intensity by scaling this common relationship to match total historical scrap use over 2020 to 2024:
\begin{equation}
s_i=
\frac{
\sum_{t=2020}^{2024}S_{i,t}
}{
\sum_{t=2020}^{2024}
\left(
\lambda_E Q^E_{i,t}
+\lambda_B Q^B_{i,t}
\right)
}.
\label{eq:country_scale}
\end{equation}
The sums again use available valid country-year observations within this period. The future scrap requirement is therefore
\begin{equation}
\widehat S_{i,t}
=s_i\left(
\lambda_E\widehat Q^E_{i,t}
+\lambda_B\widehat Q^B_{i,t}
\right).
\label{eq:requirement}
\end{equation}
Foundry and other scrap uses are not represented as a separate route because comparable production series are sparse; persistent country-specific differences are absorbed by $s_i$. The resulting national scrap balance is
\begin{equation}
\Delta_{i,t}=\widehat G_{i,t}-\widehat S_{i,t},
\label{eq:balance}
\end{equation}
with negative values indicating shortages and positive values indicating surpluses.

\subsection{Recovery and trade adjustment}

For countries with a projected shortage in 2035, we estimate how much the effective recovery rate $\rho_i$ would need to increase for additional domestic release alone to cover the shortage. Since $\rho_i$ is the total mass of the effective release kernel, increasing it while holding the relative mode weights fixed scales the delayed release component without changing its temporal profile. Projected production, true steel use, the production associated component, and the forecast anchor are held fixed. The required $\rho_i$ is capped at one, consistent with the constraint used when fitting the release model; any shortage remaining at this bound is retained. This counterfactual describes the change required in modeled delayed release and should not be interpreted as a direct forecast of achievable collection or recycling rates.

We separately construct a conditional future trade allocation using a modified RAS procedure \citep{LahrDeMesnard2004} applied to the mean bilateral steel scrap network over the five historical years from 2020 to 2024. Let $P_{ij}$ denote the recent flow from exporter $i$ to importer $j$, and let $\mathcal M$ denote the 26 modeled countries. Unlike conventional RAS balancing, which fixes gross import and export margins separately, this formulation constrains only each country's projected net trade position, so countries may import and export simultaneously. Their projected net positions satisfy
\begin{equation}
\sum_{j\neq i}X_{ij}-\sum_{j\neq i}X_{ji}
=\Delta_{i,2035},\qquad i\in\mathcal M.
\label{eq:tradebalance}
\end{equation}
Countries outside the forecasting domain remain individually represented in the trade network, without prescribed future net balances. Among the bilateral allocations satisfying the modeled-country balances, we select the one that minimizes the generalized Kullback--Leibler divergence from the historical network \citep{ChlebusKasapu2023}:
\begin{equation}
\min_{X_{ij}\geq0}
\sum_{i\neq j}
\left[
X_{ij}\ln\left(\frac{X_{ij}}{P_{ij}^{\epsilon}}\right)
-X_{ij}+P_{ij}^{\epsilon}
\right].
\label{eq:tradeKL}
\end{equation}
Here $P_{ij}^{\epsilon}$ equals the historical flow on existing links, while previously absent links receive a small positive floor to permit reallocation. Gross imports and exports therefore emerge jointly from the allocation and are not fixed by the magnitude of a country's shortage or surplus alone. External net balances emerge from the resulting bilateral flows rather than being prescribed separately. We refer to this as a modified RAS procedure because it retains the minimum change balancing logic of RAS while replacing separate gross margins with the net balance constraint above. The resulting network is a conditional minimum change allocation based on recent trade structure, not a market equilibrium forecast. Numerical details are provided in the Supplementary Methods.

\subsection{Copper exposure}

To characterize the quality of projected imports, we assign published copper estimates only to exporters for which comparable values are available \citep{Daigo2017,Panasiuk2022}. Countries without an explicit estimate remain unassigned.

For importer $j$, copper exposure among characterized flows is calculated as
\begin{equation}
Cu^{\mathrm{in}}_j=
\frac{\sum_{i\in\mathcal K}X_{ij}Cu_i}
{\sum_{i\in\mathcal K}X_{ij}},
\end{equation}
where $\mathcal K$ is the set of exporters with available copper estimates. We report this flow weighted mean together with the share of projected imports represented by these exporters. The resulting value is interpreted as indicative exposure among characterized flows, not as an estimate of the composition of all future imports.

\section{Results}

\subsection{Changing geography of steel scrap generation}

\begin{figure}[!htbp]
    \centering
    \includegraphics[width=\textwidth]{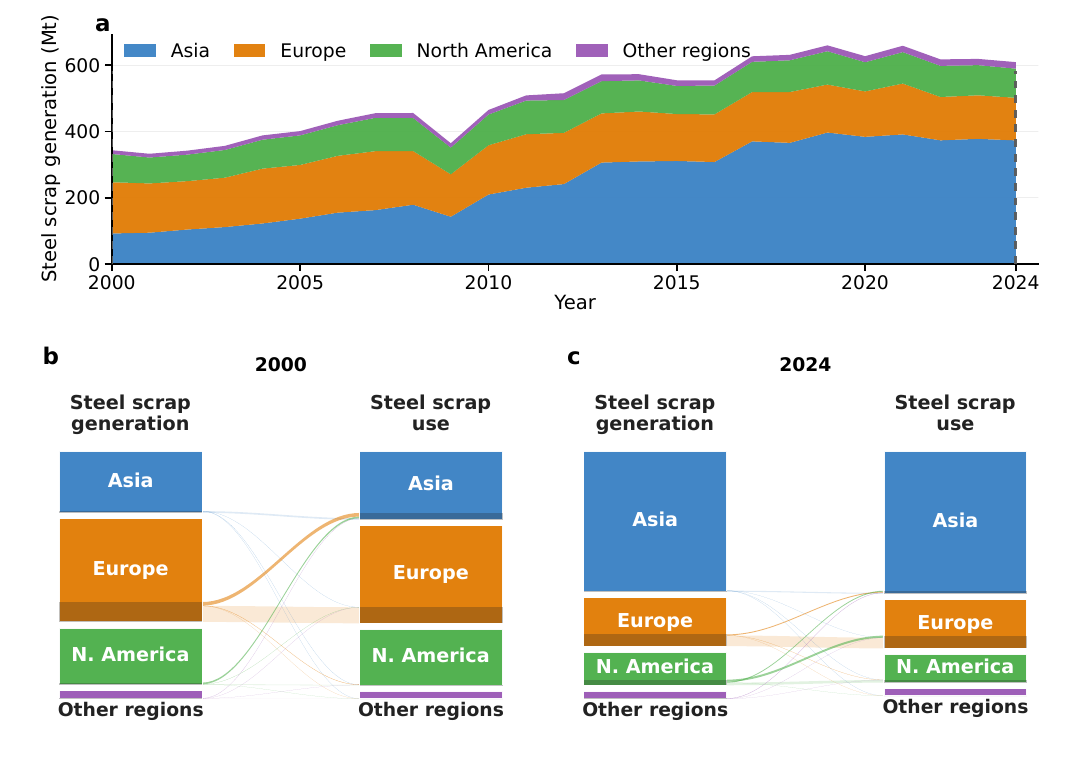}
    \caption{Historical transformation of steel scrap generation and regional trade. a, Reconstructed steel scrap generation by region from 2000 to 2024. Vertical dotted lines mark the trade snapshot years 2000 and 2024. b,c, Regional steel scrap generation, use, and gross trade in steel scrap (HS 7204) in 2000 and 2024. Block heights represent regional generation or use, while darker overlays and ribbons show gross exports, imports, and bilateral trade aggregated by region using BACI data. Only trade flows connecting countries within the fixed sample are included.}
    \label{fig:fig1}
\end{figure}

Steel scrap generation has expanded substantially over the past two decades, but this growth has been distributed unevenly across regions. Across a fixed sample of 31 countries with complete reconstructed annual series of scrap generation and use from 2000 to 2024, annual generation increased from approximately 343~Mt to 609~Mt  (Fig.~\ref{fig:fig1}a). The largest change occurred in Asia, where generation rose from about 92~Mt to 373~Mt and its share of the total increased from 27\% to 61\%. Over the same period, generation in Europe declined from about 155~Mt to 129~Mt, while North America remained comparatively stable at about 85~Mt and 88~Mt, respectively. By 2024, Asia therefore accounted for the majority of steel scrap generation within this sample, marking a substantial shift in the regional distribution of the scrap base.

Scrap use and trade changed alongside this shift in generation (Fig.~\ref{fig:fig1}b,c). In 2000, Asia, Europe, and North America were much closer in scale, with interregional trade connecting their different generation and use balances. By 2024, Asia had become dominant in both generation and use. Within the trade network connecting the 31 countries, European gross scrap exports increased slightly from about 30 Mt to 31 Mt, while imports rose from about 24 Mt to 34 Mt. North American exports increased from about 3 Mt to 15 Mt, and Asia remained a net importer in both years. The historical record therefore shows not only a larger scrap system, but also a marked redistribution of its sources, uses, and trade relationships. These contrasting regional trajectories provide the basis for asking whether national steel histories contain sufficiently stable information to predict subsequent scrap release.

\FloatBarrier

\subsection{Historical steel use predicts national scrap release}

\begin{figure}[!htbp]
    \centering
    \includegraphics[width=\textwidth]{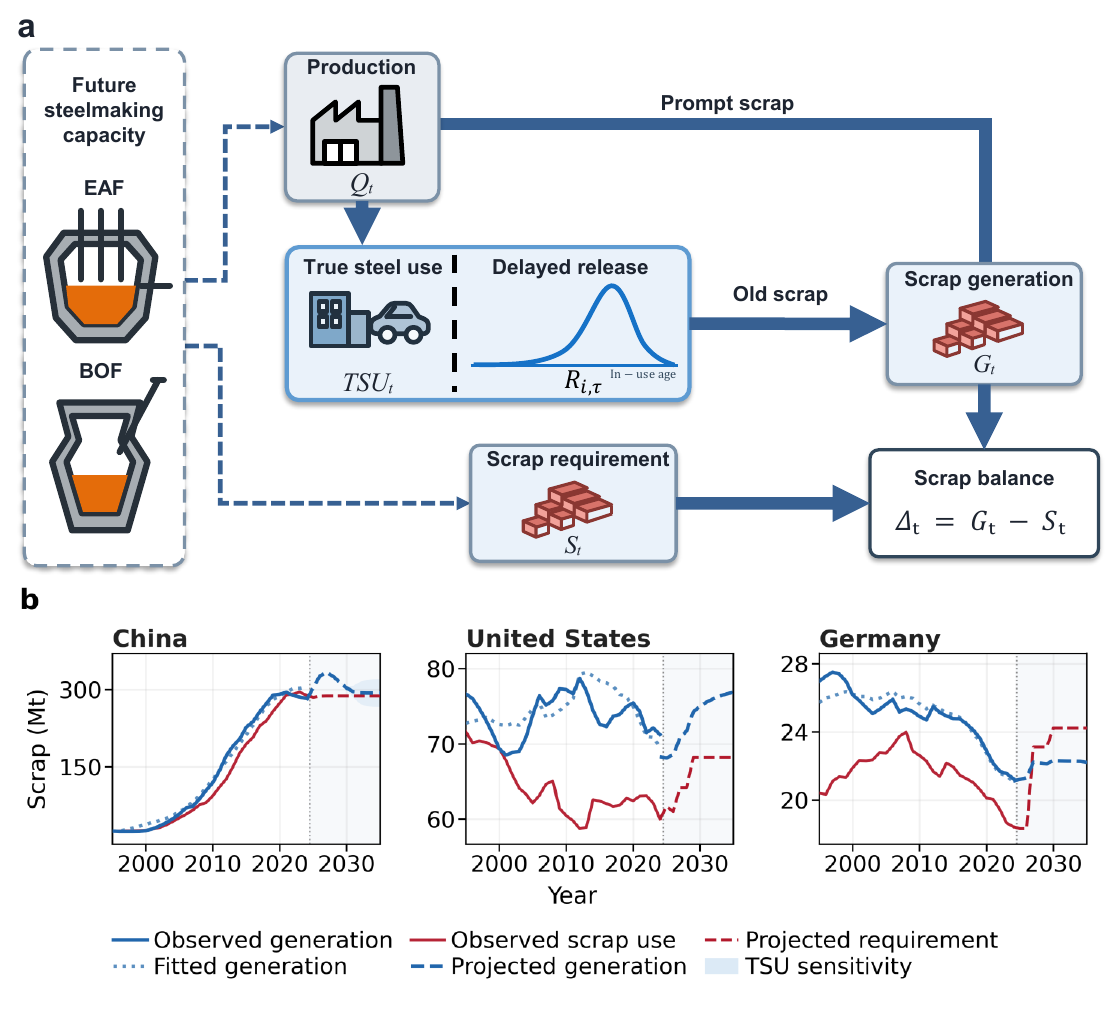}
    \caption{Framework for projecting national steel scrap generation and balance with representative trajectories. a, Scrap generation combines prompt scrap from current production with old scrap released from past true steel use through the country-specific effective release kernel $R_{i,\tau}$. Planned EAF and BOF capacities determine future steel production and scrap requirements, yielding projected scrap generation $G_t$, scrap requirement $S_t$, and balance $\Delta_t=G_t-S_t$. b, Representative national trajectories for China, the United States, and Germany. Blue lines show scrap generation and red lines show scrap use or requirement; solid lines indicate reconstructed historical values, dotted blue lines the historical fit, and dashed lines projections. Historical curves show five year moving averages, whereas projected generation is anchored to the annual reconstructed value in 2024. Light blue shading indicates sensitivity to a $\pm10\%$ change in future true steel use.}
    \label{fig:fig2}
\end{figure}

The regional shifts in scrap generation raise a broader question: whether national steel histories contain enough information to predict where scrap will become available in the future. To address this question, we apply the forecasting framework that follows steel from production and use to its subsequent return as scrap (Fig.~\ref{fig:fig2}a). A fraction of steel becomes prompt scrap during production and fabrication. Steel entering domestic use, including steel contained in imported products, contributes to true steel use and later returns as old scrap. We describe this delayed release with a country specific kernel that weights steel used at different times in the past. The kernel and associated parameters are estimated so that historical steel production and true steel use reproduce the reconstructed trajectory of scrap generation. In most countries, the fitted kernel requires only one or two active modes.

The model uses harmonized steel accounts through 2024 and is evaluated chronologically before any future projection is made. In the final out-of-sample test, models fitted using data through 2019 predict scrap generation from 2020 to 2024. We evaluate both the inferred-release relationship using steel production and true steel use, and the full forecasting framework in which these inputs must also be predicted. Of the 31 countries evaluated, 26 achieve a WAPE of at most 20\% in both tests. We retain these countries for the subsequent projections; together, they account for approximately 92\% of modeled scrap generation in 2024. Within this selected set, pooled end-to-end WAPE is 7.82\%, compared with 8.99\% for the persistence benchmark. Forecast errors are particularly low in South Korea (2.5\%), Japan (2.9\%), and Germany (4.2\%), whereas substantially larger errors in Russia (39.9\%) and Ukraine (111.3\%) exclude them from the validated domain. Detailed validation procedures and country level results are reported in the Methods and Supplementary Information.

For projections from 2025 to 2035, planned EAF and BOF capacities provide the main forward-looking input. Capacity changes determine projected route-specific steel production, which is combined with projected true steel use and the fitted release model to estimate future changes in scrap generation. The same steelmaking activity determines scrap requirements from historically inferred scrap intensities. This yields projected scrap generation, $\widehat G_{i,t}$, scrap requirement, $\widehat S_{i,t}$, and the national scrap balance, $\Delta_{i,t}=\widehat G_{i,t}-\widehat S_{i,t}$, for country $i$ and year $t$. The resulting trajectories differ substantially across countries (Fig.~\ref{fig:fig2}b). China shows an initial increase in projected generation followed by a gradual decline, the United States remains in surplus, and Germany develops a domestic shortage.

\FloatBarrier

\subsection{Planned steelmaking capacity diverges from domestic scrap supply}

\begin{figure}[!htbp]
    \centering
    \includegraphics[width=\textwidth]{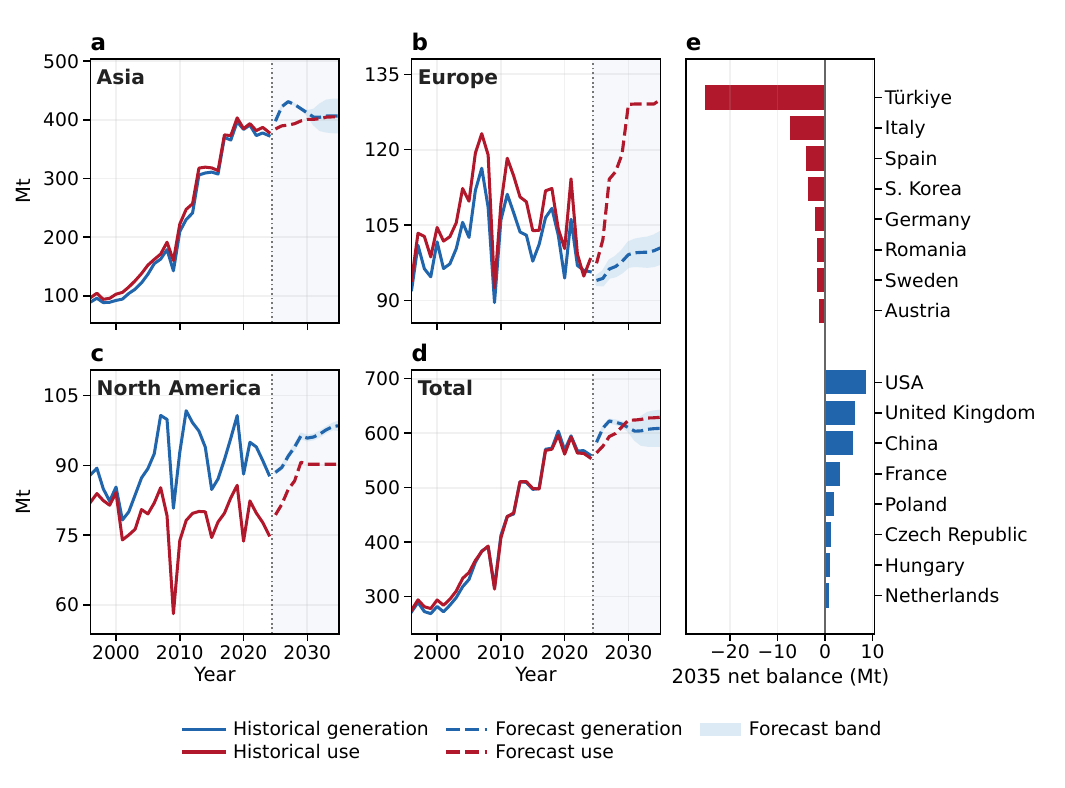}
     \caption{Regional scrap generation and requirements with projected national balances.
    All panels include only countries retained in the forecasting domain.
    a--d, Historical scrap generation and use through 2024 and projections of generation and requirements from 2025 to 2035 for Asia, Europe, North America, and all 26 modeled countries, respectively. Vertical dotted lines mark the start of the projection period, and light blue bands show the sensitivity of projected generation to a $\pm10\%$ change in future true steel use.
    e, Largest projected national shortages and surpluses in 2035. Scrap balance is defined as projected generation minus projected requirement, with negative values indicating shortages and positive values indicating surpluses.}
    \label{fig:fig3}
\end{figure}

We carry the 26 countries retained by the out-of-sample validation into the 2025 to 2035 projections. Their models are refitted through 2024 and projected using the planned steelmaking capacity pathway described above. For regional aggregation, we use the same country grouping as in the historical analysis: Asia contains the modeled East, South, and Southeast Asian countries, while Türkiye is grouped with Europe; countries outside Asia, Europe, and North America remain included in the aggregate. In Fig.~\ref{fig:fig3}d, Total denotes the aggregate across all 26 countries retained for projection.

In Fig.~\ref{fig:fig3}a--d, we aggregate these country-level projections to compare the evolution of scrap generation and requirements across regions. Asia remains the largest scrap system, with a temporary surplus that narrows towards 2035 as generation declines from its projected peak and requirements increase. Europe follows a different trajectory, with relatively stable generation but a rising requirement that creates a regional shortage of about 29.5 Mt in 2035, including a shortage of 25.3 Mt in Türkiye. North America remains in surplus, but its scrap requirements grow faster than generation, narrowing the regional surplus relative to 2024. Across the 26 retained countries, projected generation reaches 608.9 Mt against a requirement of 629.1 Mt in 2035, leaving an aggregate shortage of 20.2Mt, or 3.2\% of total requirements. This relatively small aggregate gap masks much larger national and regional imbalances.

We next examine the same projections at the country level (Fig.~\ref{fig:fig3}e). T\"urkiye has the largest projected domestic shortage in 2035 at about 25.3~Mt, followed by Italy at about 7.3~Mt; substantial shortages also emerge in Spain, South Korea, and Germany. In contrast, the United States, the United Kingdom, and China show the largest projected national surpluses. Across the retained countries, domestic shortages sum to 50.8 Mt and surpluses to 30.5 Mt, revealing a much larger geographical mismatch than the aggregate shortage alone suggests.

\FloatBarrier

\subsection{Trade and effective recovery redistribute national constraints}

To address the projected domestic scrap shortages, we examine two alternative strategies: greater effective recovery and trade adjustments. The former increases domestic scrap availability, while the latter redistributes existing scrap through changes in gross imports and exports.

\begin{figure}[!htbp]
    \centering
    \includegraphics[width=\textwidth]{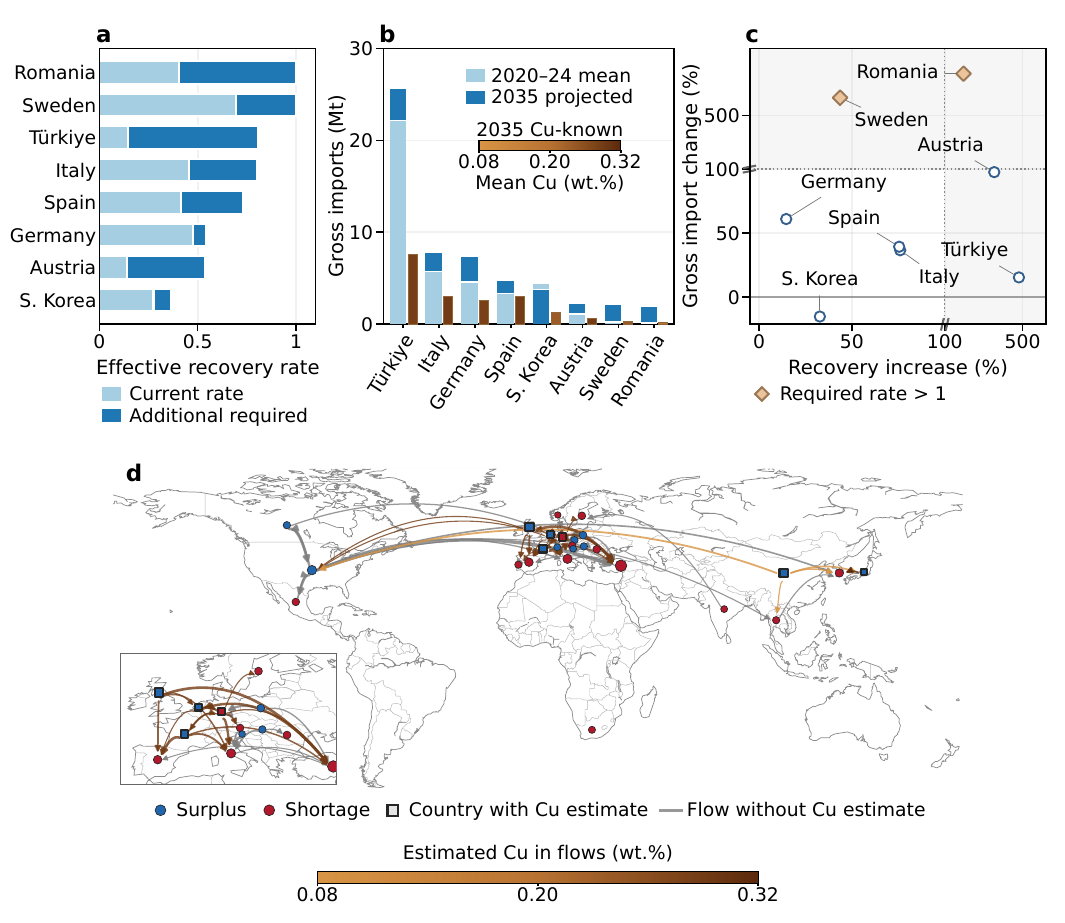}
    \caption{Trade and effective recovery adjustments under projected 2035 scrap imbalances.
    a, Fitted effective recovery rates and additional increases required to close projected domestic scrap shortages in 2035, subject to an upper bound of one. Light blue bars show fitted rates, and dark blue extensions show additional recovery.
    b, Historical mean gross scrap imports from 2020 to 2024 and projected gross imports in 2035 for the same countries. Separate bars show projected imports from exporters with available copper estimates, shaded by their copper proxies averaged by trade volume.
    c, Relative increases in effective recovery and changes in gross imports under the two adjustment scenarios, measured against fitted recovery rates and historical mean imports, respectively. Values above 100\% are logarithmically compressed. Diamonds indicate countries requiring an effective recovery rate above one, with the displayed recovery increases capped at this bound.
    d, Conditional bilateral scrap trade allocation among the 26 modeled countries. Node colors indicate surpluses (blue) and shortages (red), and node sizes reflect their magnitudes. Square nodes with thick outlines identify countries with available copper estimates. Link widths represent trade volumes, and link colors indicate copper proxies assigned to exporters, with grey denoting unavailable estimates. The inset enlarges the European network. For clarity, only the largest flows accounting for approximately 90\% of trade among the modeled countries are displayed.}
    \label{fig:fig4}
\end{figure}

We first estimate the increase in effective recovery required to close projected domestic scrap shortages in 2035 through greater domestic scrap release alone (Fig.~\ref{fig:fig4}a). The required adjustment is expressed through the model-inferred effective recovery rate, which ranges from zero to one and describes the overall magnitude of delayed scrap release rather than an observed recycling rate. T\"urkiye requires an increase from approximately 0.14 to 0.81, while Austria requires an increase from 0.14 to 0.54. Germany and South Korea require smaller adjustments. For Sweden and Romania, the required rate exceeds one, indicating that their projected shortages cannot be eliminated even at the upper bound of effective recovery.

We next examine how international trade could accommodate the projected scrap imbalances. Since material balances do not uniquely determine bilateral trade, we construct a conditional allocation using a net-balance-constrained, minimum-divergence procedure. We match the projected net trade balances of the 26 validated countries while retaining individual trading partners outside this domain. Only the modeled countries have prescribed net balances. The balances of external trading partners emerge from the allocation, while trade between external partners retains its historical structure.

Figure~\ref{fig:fig4}b compares projected gross scrap imports in 2035 with their historical averages from 2020 to 2024. Most of the countries shown require greater imports under the trade scenario, with particularly large relative increases in Sweden and Austria. In contrast, projected imports decline in South Korea despite its domestic scrap shortage.

Trade also affects the quality of scrap available to importing countries, as scrap composition differs across exporters \citep{Panasiuk2022}. Residual elements such as copper can accumulate through repeated steel recycling and limit the use of scrap in products with strict composition requirements \citep{Daehn2017,Watari2023,Raabe2024}. Since comparable country-level copper data remain limited, we use published copper concentrations in recycled steel as indicative proxies for scrap originating from selected exporters\citep{Daigo2017,Panasiuk2022}. Figure~\ref{fig:fig4}b also shows the volume of projected imports from exporters and the corresponding copper proxies averaged by trade volume. Among the countries shown, T\"urkiye receives the largest volume of scrap from these exporters, followed by Spain and Italy. However, the characterized share of imports varies considerably, from about 12\% in Romania to 65\% in Spain, limiting comparisons of overall import quality across countries.

Figure~\ref{fig:fig4}c compares the relative increases in effective recovery and changes in gross imports under the two adjustment scenarios. T\"urkiye and Austria require increases in effective recovery of approximately 463\% and 278\%, respectively, whereas their gross imports increase by about 15\% and 98\% under the trade scenario. In contrast, South Korea  has a smaller projected domestic shortage than its historical net imports, and its projected gross imports fall below historical averages. These results show that the adjustments required under each strategy vary substantially across countries, depending on their existing recovery levels and trade patterns.

Finally, Fig.~\ref{fig:fig4}d visualizes the subset of projected 2035 trade flows connecting the 26 validated countries. Blue and red nodes indicate projected domestic surpluses and shortages, with their size reflecting the imbalance. Link widths represent trade volumes, and link colors indicate copper proxies assigned to the flows. Square nodes identify countries with available copper estimates. The dense European connections and several longer distance links illustrate how the historical network is reallocated under the projected balances.

\FloatBarrier

\section{Discussion}

\subsection{Implications of the projected scrap transition}

The transition towards more circular steelmaking is increasing both scrap generation and scrap use, but not in the same places or at the same pace. We develop a predictive modelling framework that infers national scrap generation from historical steel production and true steel use, and combines these release dynamics with planned steelmaking capacity to project future scrap generation and requirements. This allows us to compare how the balance between scrap supply and use evolves across countries and regions. The projections indicate a temporary scrap surplus in Asia, a widening shortage in Europe, and a declining surplus in North America relative to 2024. These contrasting trajectories reflect a fundamental asymmetry: future scrap supply is inherited from past steel use, whereas future requirements are shaped by where new production capacity is built \citep{Pauliuk2013,WatariGiurcoCullen2023}.

Most existing stock-based projections estimate future scrap from sectoral steel use and assumed product lifetimes \citep{Hatayama2010,Pauliuk2013,Dworak2021,Kermeli2022,Xylia2018}. Our approach instead infers the release relationship directly from national production and use histories. This sacrifices product level detail, but enables a common model to be applied across countries and, importantly, allows its forecasts to be tested against later observations. The resulting projections therefore provide a complementary view of the steel transition, focusing on when and where secondary material is likely to become available rather than reconstructing its detailed product origin.

We examine two potential strategies for addressing the projected scrap imbalances: trade reallocation and greater effective recovery. Greater effective recovery can increase domestic scrap availability, while trade can redistribute existing material between surplus and shortage regions \citep{Pauliuk2017,Watari2025,Gao2026,OECDScrap2024}. The adjustments required under each strategy vary substantially across countries, depending on their existing trade patterns and effective recovery rates. Trade also introduces a quality dimension because imported scrap differs in composition \citep{Daehn2017,Panasiuk2022}. Our indicative copper analysis therefore suggests that future scrap access should be evaluated not only by quantity, but also by whether the available material is suitable for the intended steel grades\citep{Daehn2017,Watari2023,Raabe2024}.

However, increasing scrap imports presents challenges beyond the availability of material. China, for example, has a large domestic scrap supply, yet its participation in international scrap trade remained limited in 2025\citep{Lee2026,WorldsteelFigures2026}. Countries facing shortages may therefore need to identify alternative suppliers, potentially including North America, where substantial scrap surpluses are projected. Our framework can help identify such potential sourcing regions, although whether these surpluses can be accessed depends on transport costs, competition, trade policies, and scrap quality\citep{OECDScrap2024,OECD2026,Daehn2017}.

Increasing domestic scrap recovery presents its own challenges. Improving collection and sorting systems could increase the availability of usable scrap, while better information on its origin and composition could improve its suitability for recycling \citep{OECDCircular2024,OECDScrap2024,Companero2021}. Circular business models, such as steel buyback schemes, offer another potential means of securing scrap and improving traceability. Our estimates highlight countries where additional scrap recovery could play a particularly important role, although they do not establish whether the required increases are technically or economically achievable.

\subsection{Limitations and outlook}

The use of aggregate national data makes the framework broadly applicable but obscures some of the processes governing scrap release. Conventional stock models distinguish product groups and their lifetimes \citep{Muller2014,Xylia2018}, whereas our model relies on the temporal stability of the inferred aggregate release profile. Changes in sectoral steel use, product durability, production technology, or reuse could alter future scrap release in ways that a fixed kernel cannot capture \citep{Muller2014,HundtPothen2025}. The kernel is also restricted to lags of up to 35 years, so its total mass represents effective recovery within this horizon rather than a physical recycling rate.

Beyond the inferred release dynamics, the projected scrap balances depend on assumptions about future steel production and use, while their resolution through trade depends on the availability and accessibility of scrap. Planned capacity does not uniquely determine realized steel output, and the conditional trade allocation preserves recent bilateral structure rather than allowing prices, competition, transport costs, tariffs, and policy responses to reshape the market. Such effects can be substantial. Recent changes in European steel trade policy, including the tariff quotas and duties on steel product imports introduced in 2026\citep{EUSteel2026}, could affect domestic steel production and thereby alter scrap requirements and international material flows within the projection horizon. In addition, new EAF capacity is assigned historical scrap intensities, so requirements may be overstated where announced projects are designed to run largely on direct reduced iron. Scrap quality introduces a related uncertainty because comparable composition data remain available for only part of the trade network.

Future work could therefore combine the material release framework with more detailed models of evolving steel use and an endogenous representation of production, demand, prices, trade, policy, and scrap quality. This would allow changes in scrap availability to feed back into steelmaking and trade rather than treating these components sequentially. As new observations become available, they will also provide direct prospective tests of the inferred release dynamics and help identify when a common aggregate description is sufficient and when additional country-specific structure is required.

Overall, our results show that the transition towards greater scrap use is not determined by aggregate scrap availability alone. Historical steel production and use provide a basis for forecasting national scrap release, while the resulting projections reveal substantial mismatches between future availability and steelmaking requirements. Addressing these mismatches requires attention to where and when scrap becomes available, how it can be redistributed or recovered, and whether its quality meets future production needs.

\section*{Data availability}
The processed BACI bilateral scrap trade data, GEM steelmaking capacity data, national scrap forecasts, future trade scenarios, and model validation results are available at \url{https://github.com/42megaparsec/steel-scrap-dynamics}. Historical steel production and consumption data obtained from worldsteel are not redistributed due to licensing restrictions and must be obtained from the original provider.

\section*{Code availability}
The repository provides Python code for data validation, scrap generation calculations using the fitted model parameters, and visualization of the released data and results. Documentation and instructions for reproducing these analyses are also included.

\section*{Supporting Information}
Steel and scrap data reconstruction, steelmaking capacity projections,
model formulation and validation, national scrap forecasts, recovery
and trade scenarios, and copper exposure analysis are provided in the Supplementary Information below.

\section*{Author contributions}
D.L. and P.K. conceptualized the study. D.L., P.K., and J.S. developed the methodology. D.L. collected the data, performed the formal analysis and validation, prepared the visualizations, and wrote the original draft. J.H. curated the data. P.K. supervised the research. P.K., J.H., and J.S. reviewed and edited the manuscript.

\section*{Competing interests}
The authors declare no competing interests.

\section*{Funding}
On behalf of the Supply Chain Intelligence Institute Austria (ASCII), we acknowledge financial support from the Austrian Federal Ministry for Economy, Energy and Tourism (BMWET) and the Federal State of Upper Austria. The work was financially supported by voestalpine. The funder had no role in study design, data collection and analysis, decision to publish, or preparation of the manuscript.

\clearpage
\begin{center}
{\LARGE\bfseries Supplementary Information\par}
\vspace{0.6em}
{\large Historical steel use shapes the geography of future scrap availability\par}
\end{center}
\vspace{0.75em}
\setcounter{section}{0}
\setcounter{figure}{0}
\setcounter{table}{0}
\setcounter{equation}{0}
\renewcommand{\thefigure}{S\arabic{figure}}
\renewcommand{\thetable}{S\arabic{table}}
\renewcommand{\theequation}{S\arabic{equation}}
\renewcommand{\theHsection}{supp.\arabic{section}}
\renewcommand{\theHfigure}{supp.\arabic{figure}}
\renewcommand{\theHtable}{supp.\arabic{table}}
\renewcommand{\theHequation}{supp.\arabic{equation}}
\newcommand{\placeholder}[1]{\textcolor{red}{[#1]}}

\setcounter{topnumber}{3}
\setcounter{bottomnumber}{2}
\setcounter{totalnumber}{5}
\renewcommand{\topfraction}{0.92}
\renewcommand{\bottomfraction}{0.85}
\renewcommand{\textfraction}{0.06}
\renewcommand{\floatpagefraction}{0.70}
\setlength{\textfloatsep}{12pt plus 2pt minus 2pt}
\setlength{\floatsep}{10pt plus 2pt minus 2pt}
\setlength{\intextsep}{10pt plus 2pt minus 2pt}
\setlength{\abovecaptionskip}{6pt}
\setlength{\belowcaptionskip}{2pt}
\linespread{0.975}\selectfont
\setcitestyle{numbers,square}

\section{GEM capacity chronology and source-data horizon}

The future steel production pathway uses unit level capacity records from the Global Energy Monitor (GEM) Global Iron and Steel Tracker, June 2026 release~\cite{GlobalEnergyMonitor2026}. Annual active capacity is reconstructed from unit status and reported start, idling, and retirement dates. Operating units with unknown start dates, and retired or mothballed units with dated end events but unknown start dates, are included in the 2000 baseline. Projects without a usable start year are excluded from the annual capacity series.

\begin{figure}[!htbp]
    \centering
    \includegraphics[width=\textwidth]{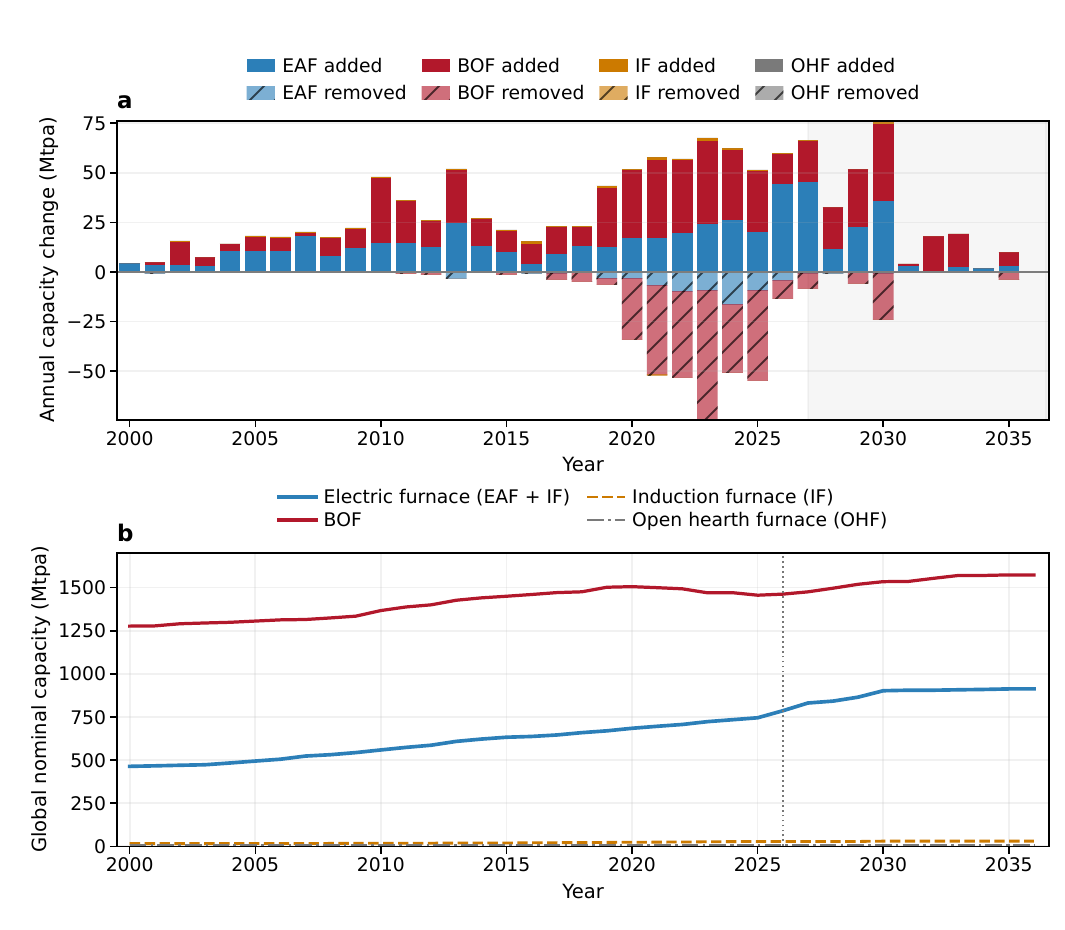}
    \caption{\textbf{GEM steelmaking capacity chronology.} a, Annual capacity additions and removals by furnace type; shading indicates future project dates. b, Active capacity reconstructed from unit records. The electric furnace series combines EAF and IF; IF and OHF are also shown separately as route diagnostics, not additional capacity. The dotted line marks 2026. Both panels extend through 2036.}
    \label{fig:S1}
\end{figure}

Supplementary Fig.~\ref{fig:S1} shows annual capacity additions and removals alongside the resulting active capacity. Baseline assignments contribute to capacity stocks but do not generate additions in 2000. For forecasting, EAF and IF capacities are combined, as are BOF and OHF capacities. The separate IF and OHF curves show the furnace composition of the source data and are not additional capacity.

Future projects represent planned rather than guaranteed capacity. Historical backtests use capacity paths reconstructed from the June 2026 dataset, not forecasts available at the historical origins. These tests therefore evaluate production forecasts conditional on the retrospectively reconstructed capacity paths. The figure extends through 2036, one year beyond the projection horizon.

Table~\ref{tab:sources} summarizes the sources and the specific role of each in the reconstruction. Historical mass quantities are harmonized to thousand tonnes (kt), with BACI trade weights converted from tonnes before aggregation. The national steel and scrap accounts and the bilateral trade network are distinct data products: historical national imports and exports follow a Worldsteel-first hierarchy, whereas the bilateral prior used for future trade allocation is constructed from BACI HS~7204. Observations, source-based fallback values, and reconstructed quantities retain their provenance in the intermediate datasets. The historical regional comparison in Fig.~1 uses a fixed sample of 31 countries with complete reconstructed annual series of scrap generation and use from 2000 to 2024. Bilateral trade is restricted to flows connecting these countries. Regional net imports in this comparison may therefore differ from the difference between reconstructed scrap use and generation, which is based on national accounts.

\begin{table}[!htbp]
\centering
\caption{Principal data sources used in the analysis.}
\label{tab:sources}
\begin{tabularx}{\textwidth}{@{}p{0.25\textwidth}X@{}}
\toprule
Source & Data and role \\
\midrule
Worldsteel Steel Statistical Yearbooks & National steel production by furnace route, pig iron, DRI, scrap consumption, apparent and true steel use, and trade~\cite{Worldsteel2025}. \\
Modern Casting and World Foundry Organization & Iron casting production used to reconstruct historical scrap consumption~\cite{MCCensusSeries,WFO2024}. \\
BACI trade database & Trade in scrap (HS 7204), pig iron (HS 7201), DRI (HS 7203), and selected steel products; bilateral trade network~\cite{GaulierZignago2010}. \\
Global Energy Monitor & Furnace capacity, operating status, and project dates for future production scenarios~\cite{GlobalEnergyMonitor2026}. \\
Published scrap quality studies & Exporter copper concentration estimates for indicative import exposure~\cite{Panasiuk2022}. \\
\bottomrule
\end{tabularx}
\end{table}

\section{Worldsteel Yearbook extraction and historical data reconstruction}

The World Steel Association's Steel Statistical Yearbooks provide annual country-level statistics on steel production, material inputs, scrap use, steel consumption, and trade. We extracted the relevant tables from PDF editions using native text where available and OCR for scanned pages, then harmonized country names, units, and variables across editions.

Since successive Yearbooks often report overlapping statistical years, we compared values for each country, year, and variable across publication editions. Values supported by at least two editions within a 20\% relative difference received the highest confidence, while unambiguous single-edition observations were also retained. Remaining gaps in the input data were addressed using documented accounting relations or supplementary sources (Table~\ref{tab:sources}). Direct observations and reconstructed values remain distinguishable in the processed data. The harmonized source data provide the basis for reconstructing historical scrap use and generation, as described in the following section.

\section{Historical scrap use and generation reconstruction}
\label{sec:historical_scrap}
The Worldsteel scrap consumption data in our dataset cover the period from 1975 to 1998, with coverage varying across countries. To extend these series through 2024, we exploit the material balance between ferrous inputs and the production of crude steel and iron castings. The balance uses annual crude steel production, electric furnace production, pig iron and direct reduced iron (DRI) production, and their international trade. Iron casting production is compiled from selected editions of the \emph{Census of World Casting Production} and supplemented with the \emph{WFO Global Foundry Report 2024}~\cite{MCCensusSeries,WFO2024}. Only iron castings are included; steel castings are excluded to avoid double counting with crude steel production.

For each country $i$ and year $t$, domestic pig iron and DRI availability are estimated as production plus imports minus exports:
\begin{align}
P^{\mathrm{avail}}_{i,t}
&= P^{\mathrm{prod}}_{i,t}
 + P^{\mathrm{imp}}_{i,t}
 - P^{\mathrm{exp}}_{i,t}, \\
D^{\mathrm{avail}}_{i,t}
&= D^{\mathrm{prod}}_{i,t}
 + D^{\mathrm{imp}}_{i,t}
 - D^{\mathrm{exp}}_{i,t}.
\end{align}
These quantities approximate primary iron inputs available for domestic production, neglecting inventory changes. Iron ore is not separately included because reported pig iron and DRI production are used as inputs to the balance.

Let $Q_{i,t}$ denote total crude steel production, $Q^E_{i,t}$ electric furnace production, and $C_{i,t}$ iron casting production. The required Fe input is estimated as
\begin{equation}
F^{\mathrm{required}}_{i,t}
=
\frac{f_s(Q_{i,t}-Q^E_{i,t})}{\eta_N}
+
\frac{f_s Q^E_{i,t}}{\eta_E}
+
\frac{f_c C_{i,t}}{\eta_F},
\end{equation}
where $f_s$ and $f_c$ are the assumed Fe fractions of crude steel and iron castings, while $\eta_N$, $\eta_E$, and $\eta_F$ describe the corresponding process retention factors. The foundry factor represents net Fe retention across the external system boundary, with internal foundry returns cancelling within that boundary. We approximate this retention as unity, neglecting net Fe losses during casting.

The material balance estimate of scrap consumption is then
\begin{equation}
S^{\mathrm{MB}}_{i,t}
=
\frac{
F^{\mathrm{required}}_{i,t}
-f_p P^{\mathrm{avail}}_{i,t}
-f_d D^{\mathrm{avail}}_{i,t}
}{f_{\mathrm{scrap}}},
\end{equation}
where $f_p$, $f_d$, and $f_{\mathrm{scrap}}$ are the assumed Fe fractions of pig iron, DRI, and scrap, respectively. Table~\ref{tab:fe_factors} reports the coefficients used throughout the reconstruction. These are fixed modeling assumptions rather than country-specific fitted parameters.

\begin{table}[!htbp]
\centering
\caption{Fe content and process retention factors used in the historical scrap consumption balance.}
\label{tab:fe_factors}
\begin{tabularx}{\textwidth}{@{}llrX@{}}
\toprule
Parameter & Description & Value & Basis \\
\midrule
$f_s$ & Crude steel Fe fraction & 0.980
& Representative steel composition~\cite{Chen2022Iron} \\
$f_c$ & Iron casting Fe fraction & 0.940
& Typical cast iron compositions~\cite{USEPA2003} \\
$f_p$ & Pig iron Fe fraction & 0.945
& Midpoint of the reported range~\cite{IIMA2024} \\
$f_d$ & DRI Fe fraction & 0.920
& Reported Fe content~\cite{Pauliuk2013} \\
$f_{\mathrm{scrap}}$ & Scrap Fe fraction & 0.980
& Default Fe content~\cite{SBTi2023} \\
$\eta_N$ & Non-electric steelmaking retention & 0.938
& BOF Fe yield~\cite{Pauliuk2013} \\
$\eta_E$ & Electric steelmaking retention & 0.957
& EAF Fe yield~\cite{Pauliuk2013} \\
$\eta_F$ & Net foundry Fe retention & 1.000
& Negligible net losses assumed; cf.~\cite{Cullen2012} \\
\bottomrule
\end{tabularx}
\end{table}

To combine the reported and reconstructed scrap consumption series, we retain the integrated balance estimates wherever they pass physical consistency checks. Small negative primary input balances and scrap residuals are set to zero only within specified tolerances; larger inconsistencies are rejected. Where no valid balance estimate is available, we retain the reported values. Internal gaps of up to six years between the two series are bridged by linear interpolation of the scrap consumption to crude steel production ratio.

The resulting dataset contains 959 reported values, 720 estimates from the integrated Fe balance, and 168 interpolated values. The reported and reconstructed series do not overlap within individual countries, preventing a direct comparison between the two estimates for the same year.

Missing iron casting observations are supplemented using bounded interpolation and country-specific casting to crude steel production ratios. Internal gaps of up to three years are interpolated. Recent extrapolation normally extends up to seven years, or up to fifteen years when the national ratio is supported by at least five observations and has a coefficient of variation no greater than 0.30. A separate, flagged rule permits extrapolation of up to twenty five years for countries with only one or two usable observations, subject to a ratio bound of 0.20. These estimates retain their source and quality classifications.

Domestic scrap generation is then reconstructed from the harmonized scrap consumption series and national scrap trade~\cite{Cullen2012,Dworak2021}:
\begin{equation}
G_{i,t}=S_{i,t}+E_{i,t}-I_{i,t},
\label{eq:si_g}
\end{equation}
where $S_{i,t}$ denotes harmonized scrap consumption, and $E_{i,t}$ and $I_{i,t}$ denote scrap exports and imports. Worldsteel trade statistics are preferred, with BACI HS 7204 used to fill missing observations. The reconstruction neglects inventory changes and assumes compatible accounting boundaries between scrap consumption and trade. Accordingly, reconstructed generation is treated as an operational estimate rather than a direct measurement of physical scrap release.

For the historical regional aggregates in main Figs.~1 and 3, isolated remaining missing values in scrap use are interpolated as the arithmetic mean of the preceding and following years, and scrap generation is reconstructed using the corresponding annual trade balance in Eq.~\ref{eq:si_g}. These additional estimates are used only for historical aggregation and are excluded from model fitting and validation. Figure~1 uses a fixed sample of 31 countries from 2000 to 2024. Figure~3 uses the 26 retained countries, with historical aggregation starting in 1996 to avoid an unresolved gap in the Indian series in 1995.

\section{True steel use reconstruction}

True steel use (TSU), denoted by $T_{i,t}$, accounts for steel entering domestic use, including indirect trade in manufactured products~\cite{Worldsteel2025}. We use Worldsteel TSU observations where available and otherwise reconstruct TSU from apparent steel use (ASU) and indirect steel trade:
\begin{equation}
T_{i,t}=ASU_{i,t}+M^{\mathrm{indirect}}_{i,t}-X^{\mathrm{indirect}}_{i,t}.
\label{eq:si_tsu}
\end{equation}
Remaining gaps are filled using country-specific TSU to ASU ratios estimated from years with direct TSU observations and positive ASU. Ratios outside $[0.35,2.50]$ are excluded. The remaining ratios are interpolated between observations, and the medians of up to five ratios at each boundary are extended as constant tails, with adjustments to reduce discontinuities at the transitions. Where no valid national ratio is available, we use the mean of the available national median ratios. Existing TSU estimates are retained where neither direct TSU nor the ASU based reconstruction is available. Internal gaps are filled by linear interpolation. Reconstruction for model fitting and parameter selection uses only data through the corresponding forecast origin. Conditional validation uses the reconstructed realized TSU series with the ratios fixed at that origin; end-to-end validation predicts future TSU using the upstream forecasting model.

\subsection{Reconstruction of early steel use histories}

Fitting the release model from 1990 with a maximum lag of 35 years requires TSU histories extending back to 1955. We extrapolate missing early histories using three candidate functions,
\begin{equation}
f_i(x)=
\begin{cases}
a_i, & \text{constant},\\
a_i+b_ix, & \text{linear},\\
a_i\exp(b_ix), & \text{exponential},
\end{cases}
\qquad x=t-t_{0,i},
\label{eq:si_tsu_backcast}
\end{equation}
where $t_{0,i}$ is the first year of the fitting interval. The constant is estimated from the mean of the first five fitting values, while the linear and exponential functions are fitted by least squares in the original and logarithmic scales, respectively. All fits use a centered five year moving average of the available TSU estimates. Logarithmic fitting uses a minimum TSU value of $0.001s_i^{\mathrm{TSU}}$, where $s_i^{\mathrm{TSU}}=\max(\operatorname{median}_j T_{i,j},1\,\mathrm{kt})$ over the fitting interval.

To select the functional form, we withhold the earliest five values and fit each candidate to the subsequent twelve values, reducing these windows when data are limited. Each candidate is then refitted to the earliest fifteen values for extrapolation back to 1955. We select the function with the lowest WAPE over the withheld interval among candidates yielding finite predictions within
\begin{equation}
0\leq f_i(x)\leq
\max\left(1.75\max_j T_{i,j},\,2s_i^{\mathrm{TSU}}\right),
\label{eq:si_tsu_upper}
\end{equation}
over both extrapolation intervals, with the upper bound evaluated separately for each fit. As smoothing precedes withholding, this error is used for function selection rather than independent validation.

The procedure is repeated at each forecast origin. Table~\ref{tab:si_tsu_backcast} reports the final coefficients fitted through 2024 for the 26 retained countries.

\begin{table}[!htbp]
\centering
\small
\caption{Parameters of early TSU extrapolation for the retained countries, fitted using data through 2024. Constant functions are reported as linear functions with $b_i=0$. The units of $a_i$ are Mt; $b_i$ is in Mt per year for linear functions and inverse years for exponential functions.}
\label{tab:si_tsu_backcast}
\begin{tabular}{@{}llrrr@{}}
\toprule
Country & Function & $t_{0,i}$ & $a_i$ & $b_i$ \\
\midrule
Austria        & Linear      & 1978 & 2.39169   & 0 \\
Canada         & Linear      & 1984 & 12.14072  & 0 \\
China          & Exponential & 1979 & 29.77439  & 0.066399 \\
Czech Republic & Linear      & 1992 & 1.98786   & 0 \\
France         & Linear      & 1977 & 15.93710  & 0 \\
Germany        & Exponential & 1979 & 36.99609  & -0.001180 \\
Hungary        & Linear      & 1979 & 3.25661   & 0 \\
India          & Exponential & 1979 & 9.53566   & 0.041654 \\
Italy          & Linear      & 1977 & 15.68282  & 0 \\
Japan          & Linear      & 1984 & 55.34534  & 0 \\
Mexico         & Linear      & 1979 & 7.99278   & 0 \\
Netherlands    & Exponential & 1978 & 2.94132   & 0.023835 \\
Norway         & Linear      & 1978 & 1.48237   & 0 \\
Poland         & Linear      & 1979 & 12.47956  & 0 \\
Portugal       & Linear      & 1978 & 1.18996   & 0 \\
Romania        & Linear      & 1979 & 9.32856   & 0 \\
Slovenia       & Exponential & 1992 & 0.42006   & 0.061475 \\
South Africa   & Exponential & 1979 & 4.98237   & -0.013531 \\
South Korea    & Exponential & 1981 & 5.04600   & 0.118306 \\
Spain          & Linear      & 1977 & 6.81005   & 0 \\
Sweden         & Linear      & 1984 & 2.85955   & 0 \\
Switzerland    & Exponential & 1978 & 2.30997   & 0.015425 \\
Thailand       & Exponential & 1979 & 1.35437   & 0.116121 \\
T\"urkiye      & Exponential & 1978 & 2.47667   & 0.084007 \\
United Kingdom & Linear      & 1979 & 15.47688  & 0 \\
United States  & Linear      & 1979 & 103.14220 & 0 \\
\bottomrule
\end{tabular}
\end{table}

\section{Country specific effective release model}

We model scrap generation as a response to current steel production and historical true steel use, without explicitly reconstructing product specific stocks or lifetimes~\cite{Hatayama2010,Pauliuk2013,CharpentierPoncelet2022}:
\begin{equation}
\widetilde G_{i,t}
=
\alpha_i Q_{i,t}
+
\sum_{k=1}^{K_i}\beta_{i,k}
\sum_{\tau=0}^{35}T_{i,t-\tau}H_{i,k}(\tau).
\label{eq:si_model}
\end{equation}
Here, $Q_{i,t}$ is crude steel production, $T_{i,t}$ is the harmonized true steel use series, and $H_{i,k}(\tau)$ is a normalized lognormal response over annual lags from 0 to 35 years. The first term represents scrap associated with current production, while the second captures delayed release. We constrain $0\leq\alpha_i\leq0.5$, $\beta_{i,k}\geq0$, and $\sum_k\beta_{i,k}\leq1$. The total delayed response weight, $\rho_i=\sum_k\beta_{i,k}$, defines the model's effective recovery rate.

For fixed kernel shapes, coefficients are fitted by minimizing weighted absolute error, while kernel parameters are optimized using Sobol sampling followed by Powell refinement. We consider one to five modes per country and iteratively remove modes contributing less than 0.05 in absolute weight or 10\% of the total delayed weight, refitting the remaining coefficients. If no delayed mode is retained, the model consists only of the production component. Model complexity is selected chronologically as described in Section~6, favoring simpler effective structures within 0.5 percentage points of the minimum relevant WAPE.

These kernels are empirical forecasting responses rather than physical product lifetime distributions. Their estimated shapes may reflect changes in product composition, collection, and other unobserved processes. In particular, short delays can overlap with the production term, while modes near 35 years may be influenced by the imposed kernel limit. Similarly, $\rho_i$ is a fitted aggregate parameter rather than an observed recycling or collection rate.

\section{Rolling-origin validation and country selection}

The forecasting framework is evaluated at three historical origins (Table~\ref{tab:folds}). At the 2009 origin, nominal model complexity is selected from training WAPE. At the 2014 origin, selection uses errors from the 2010--2014 conditional forecasts, and at the 2019 origin it uses pooled conditional forecast errors from 2010--2014 and 2015--2019. In each case we favor the smallest effective number of modes within 0.5 percentage points of the minimum WAPE, breaking remaining ties by nominal complexity and then error. Effective complexity is evaluated at 2009 for the first two origins and at 2019 for the final origin. Parameters are fitted using data through each corresponding origin. The final 2020--2024 fold evaluates the selected models without further fitting and is subsequently used to select the 26 countries included in the projections, so performance within this domain is conditional on the selection criterion.

\begin{table}[!htbp]
\centering
\caption{Pooled end-to-end forecast performance across historical validation periods. WAPE is aggregated over valid country and year observations within each fold. The retained domain of 26 countries is selected using the final 2020--2024 validation results.}
\label{tab:folds}
\begin{tabular}{@{}ccrr@{}}
\toprule
Forecast origin & Evaluation period & All 31 (\%) & Retained 26 (\%) \\
\midrule
2009 & 2010--2014 & 24.94 & 26.17 \\
2014 & 2015--2019 & 9.34 & 7.38 \\
2019 & 2020--2024 & 10.56 & 7.82 \\
\bottomrule
\end{tabular}
\end{table}

Two forecasting settings are considered. Conditional forecasts use observed steel production and reconstructed true steel use to evaluate the release model, whereas end-to-end forecasts predict both inputs using the upstream forecasting rules. The latter remain conditional on retrospectively reconstructed capacity trajectories rather than historical project announcements. Both settings evaluate direct model predictions. Last observation persistence provides a benchmark, and moving averages in the validation figures are used only for visualization. WAPE uses paired finite generation estimates and predictions, yielding 129 valid observations in the final retained domain because the reconstructed value for Slovenia in 2022 is missing.

\begin{figure}[!htbp]
    \centering
    \includegraphics[width=0.82\textwidth]{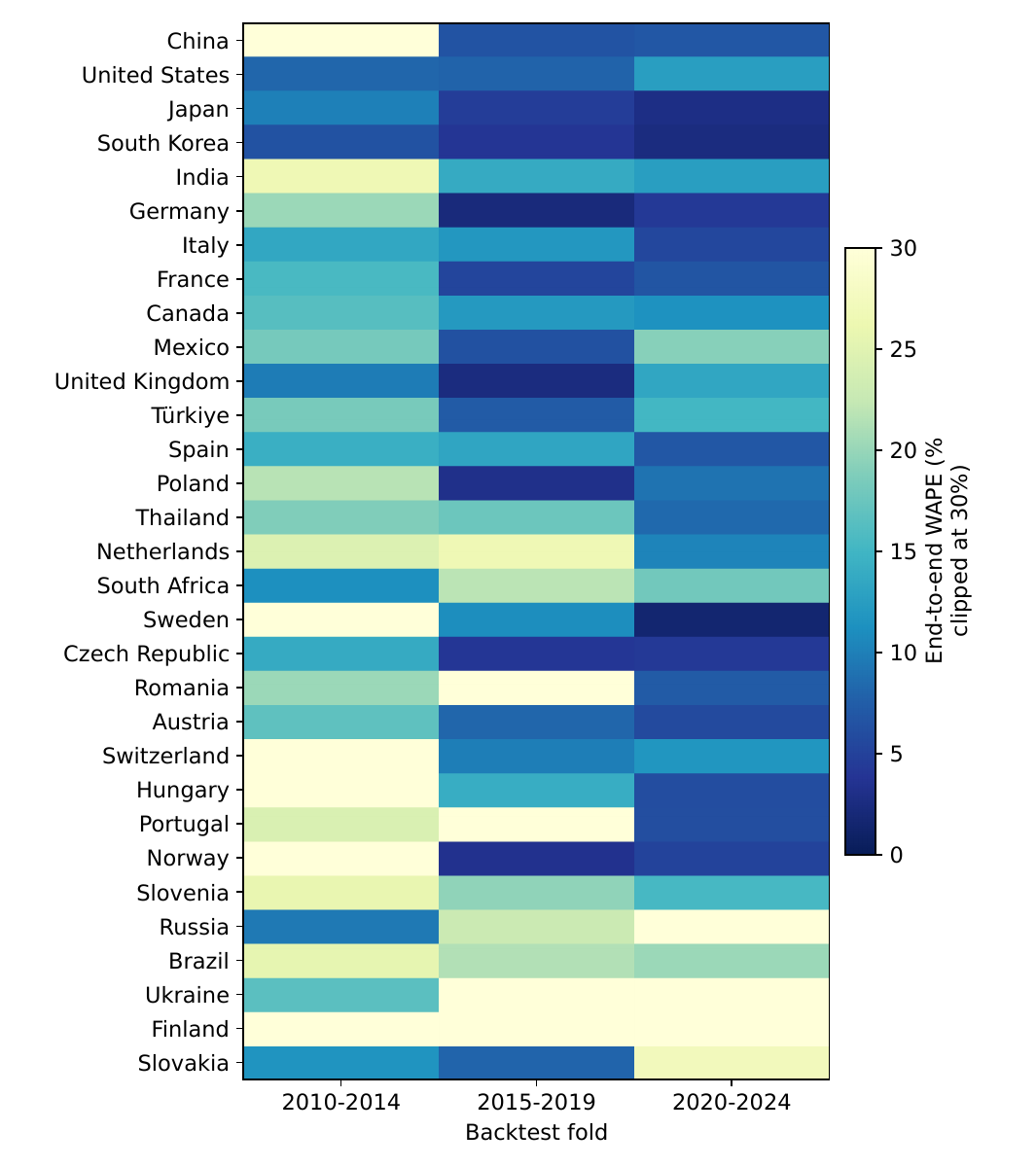}
    \caption{\textbf{Rolling-origin end-to-end scrap forecast errors.} Country-level WAPE across three historical evaluation periods. Colors are capped at 30\% for visualization; numerical results are calculated without clipping.}
    \label{fig:S2}
\end{figure}

Supplementary Fig.~\ref{fig:S2} shows country-level end-to-end WAPE across the three evaluation periods. Values above 30\% are clipped for visualization, while all performance statistics use the original errors.

\section{Upstream production and true steel use forecasts}

The forecasting framework uses common equations across countries, with country-specific parameters estimated at each forecast origin $o$. Crude steel production is projected from changes in route capacity:
\begin{equation}
\begin{aligned}
\widehat Q^r_{i,t}
&=\max\left[
0,Q^r_{i,o}
+u^r_{i,o}(C^r_{i,t}-C^r_{i,o})
\right],\qquad r\in\{E,B\},\\
\widehat Q_{i,t}
&=\widehat Q^E_{i,t}
+\widehat Q^B_{i,t}
+Q^{\mathrm{other}}_{i,o}.
\end{aligned}
\label{eq:si_qforecast}
\end{equation}
Here $C^E$ and $C^B$ denote route capacities. If the route production levels at the origin exceed total production in sum, they are scaled proportionally to match that total. The residual $Q^{\mathrm{other}}_{i,o}=Q_{i,o}-Q^E_{i,o}-Q^B_{i,o}$ is held constant. Utilization ratios are calculated as total route production divided by total route capacity over the five years ending at $o$, using paired valid observations. Only observations with positive capacity and annual utilization ratios in $[0,1.25]$ are used. Where no valid national ratio is available, we use the corresponding aggregate utilization across countries.

True steel use is projected using the same anchoring principle:
\begin{equation}
\widehat T_{i,t}
=
\max\left[
T_{i,o}
+r_{i,o}\left(\widehat Q_{i,t}-Q_{i,o}\right),
0
\right],
\label{eq:si_tsuforecast}
\end{equation}
where $r_{i,o}$ is the ratio of total true steel use to total crude steel production over the same five year period, using paired observations with positive production and annual TSU to production ratios in $[0.25,3]$. If no valid ratio is available, TSU is held at its level at the origin.

All parameters are estimated using observations available through each forecast origin. However, the historical capacity trajectories are reconstructed retrospectively from the GEM dataset rather than from project announcements available at those origins. The resulting validation therefore evaluates the full forecasting chain conditional on the supplied capacity trajectories.

\section{Historical consistency of national scrap balances}

\begin{figure}[!htbp]
    \centering
    \includegraphics[width=0.78\textwidth]{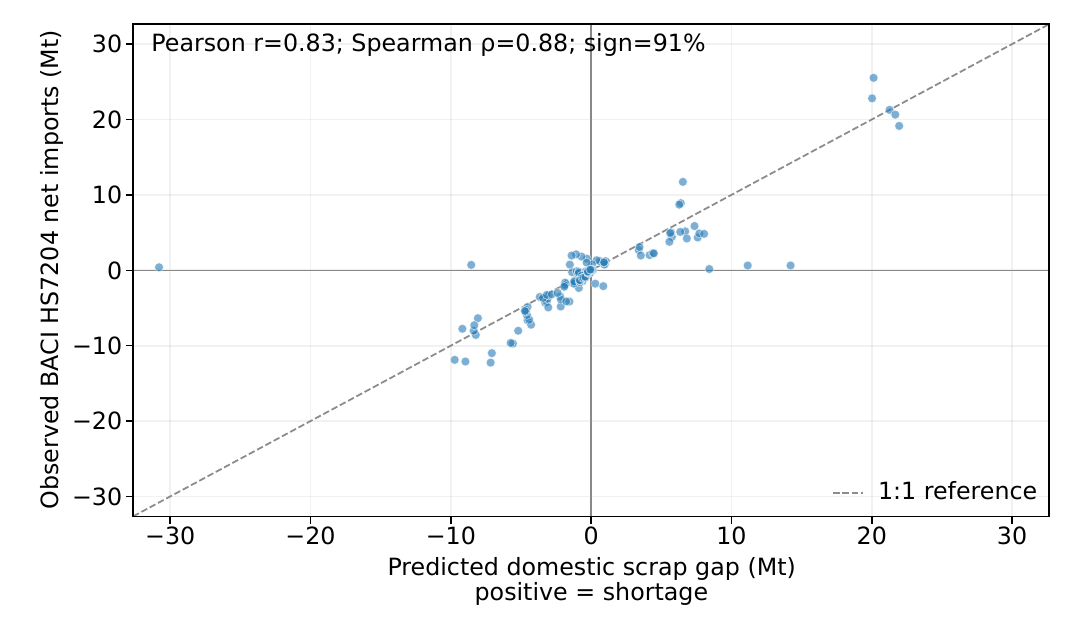}
    \caption{\textbf{Historical consistency between predicted scrap gaps and observed net imports.} Predicted domestic scrap gaps versus BACI HS~7204 net imports during 2020--2024 for 130 observations across 26 countries. Positive values indicate shortages, and the dashed line represents equality. Pearson correlation, Spearman correlation, and sign agreement are reported in the panel.}
    \label{fig:S3}
\end{figure}

To assess whether the forecasting framework captures national scrap imbalances, we compare predicted domestic shortages and surpluses with observed BACI HS~7204 net imports during 2020--2024 (Supplementary Fig.~\ref{fig:S3}). The predicted gap is calculated as scrap requirements from the route intensity model minus generation from the end to end forecast. Positive values indicate shortages, while negative values indicate surpluses. Both the release model and the scrap requirement model are estimated using data through 2019.

Across 130 country and year observations in the retained domain of 26 countries, the predicted gap correlates with observed net imports, with Pearson $r=0.827$, Spearman $\rho=0.879$, and matching signs in 90.77\% of observations. This comparison uses observed BACI trade and predicted gaps, including the prediction for Slovenia in 2022, for which reconstructed generation is missing. This relationship provides a consistency check rather than independent validation, since scrap trade also enters the historical reconstruction of domestic generation. Moreover, it does not establish the accuracy of the subsequent bilateral trade allocation, which depends on additional assumptions about trading relationships.

\section{Applicability domain and aggregate validation performance}

We define the applicability domain using country-level forecast errors in the final 2020--2024 validation period. Countries are retained only if both conditional and end-to-end forecasts satisfy:
\begin{equation}
\mathrm{WAPE}^{2020\text{--}24}_{\mathrm{conditional}}\leq20\%,
\qquad
\mathrm{WAPE}^{2020\text{--}24}_{\mathrm{E2E}}\leq20\%.
\label{eq:si_domain}
\end{equation}
The earlier validation periods inform model selection but not this criterion. Although the final period is excluded from model fitting, its errors determine which countries are retained.

\begin{figure}[!htbp]
    \centering
    \includegraphics[width=\textwidth]{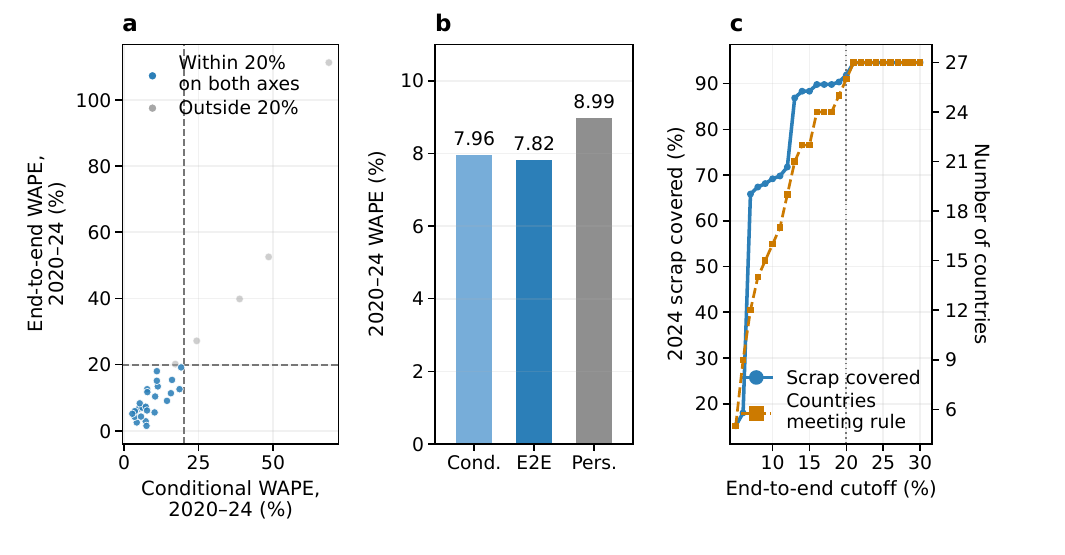}
    \caption{\textbf{Forecast performance and applicability domain.} a, Country level conditional and end-to-end WAPE during 2020--2024. Dashed lines indicate the 20\% selection thresholds, with blue points representing retained countries. b, Pooled WAPE of conditional, end to end, and persistence forecasts for the retained countries. c, Number of retained countries and their share of reconstructed 2024 scrap generation within the 31-country modeling domain as the end to end threshold varies, holding the conditional threshold at 20\%. The dotted line marks the selected 20\% cutoff.}
    \label{fig:S4}
\end{figure}

These criteria select 26 of the 31 modeled countries, accounting for approximately 92\% of their reconstructed scrap generation in 2024 (Supplementary Fig.~\ref{fig:S4}). Within this domain, the pooled 2020--2024 WAPE is 7.96\% for conditional forecasts, 7.82\% for end-to-end forecasts, and 8.99\% for last observation persistence. Across all 31 countries, the corresponding end-to-end and persistence errors are 10.56\% and 9.54\%. The retained-domain performance estimates are therefore conditional on country selection, and the 92\% coverage refers to the modeled countries rather than global scrap generation.

\section{Country-level fits and effective release responses}

\begin{figure}[!htbp]
    \centering
    \includegraphics[width=\textwidth]{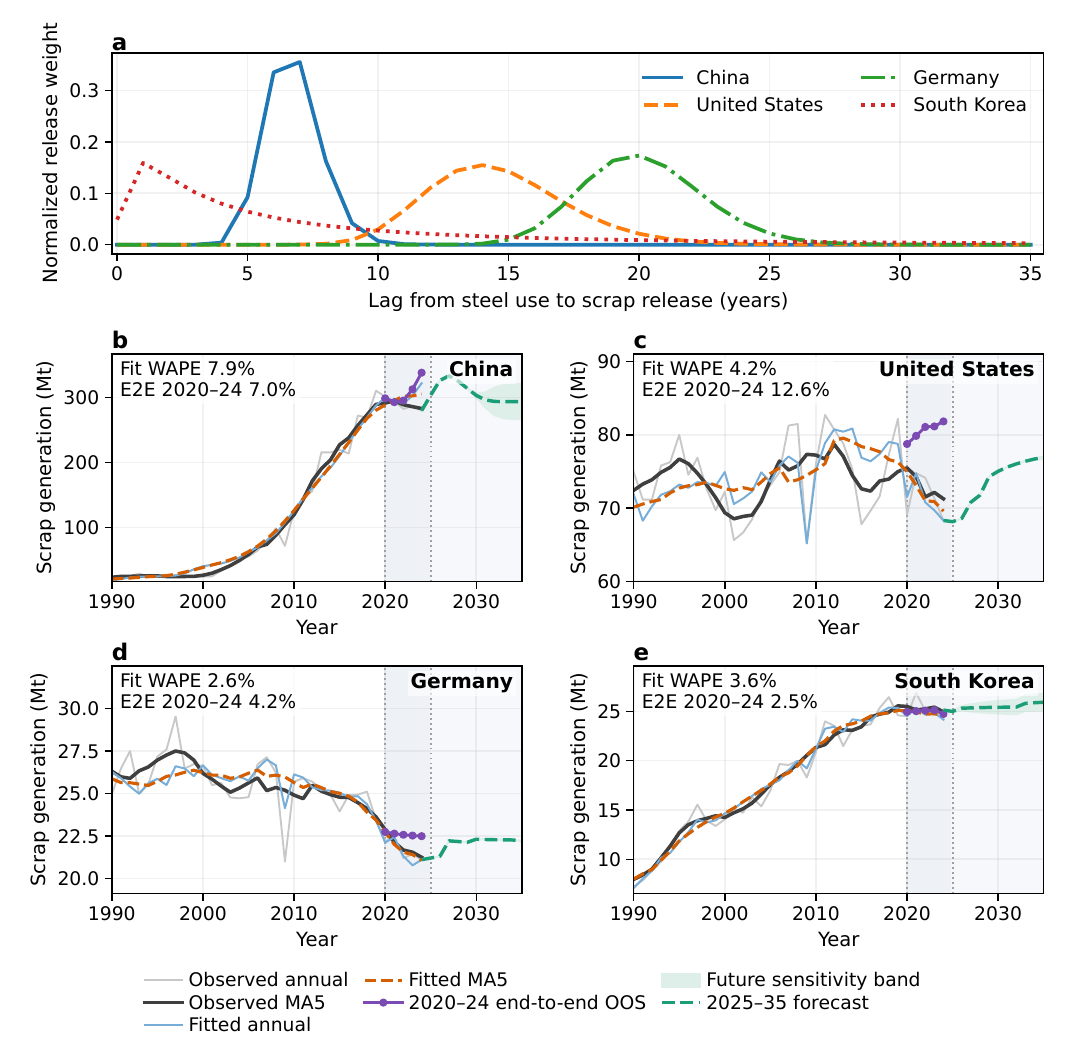}
    \caption{\textbf{Effective release responses and scrap generation forecasts for four countries.} a, Normalized delayed response profiles for China, the United States, Germany, and South Korea over lags of 0--35 years. b--e, Annual reconstructed and fitted scrap generation, 2020--2024 end-to-end predictions, and 2025--2035 projections. Moving averages are shown for visual reference. Fit WAPE refers to the final historical fit, while E2E WAPE measures performance in the 2020--2024 validation period. The shaded future range represents a $\pm10\%$ sensitivity to projected TSU in the delayed response.}
    \label{fig:S5}
\end{figure}

Supplementary Fig.~\ref{fig:S5} compares the effective release responses and scrap generation trajectories of China, the United States, Germany, and South Korea. The country panels show historical observations and fitted values, out-of-sample predictions for 2020--2024, and projections through 2035. Five year moving averages are included for visualization. The shaded projection range reflects a $\pm10\%$ change in future TSU entering the delayed response, rather than a statistical confidence interval.

\begin{figure}[!htbp]
    \centering
    \includegraphics[width=\textwidth,height=0.85\textheight,keepaspectratio]{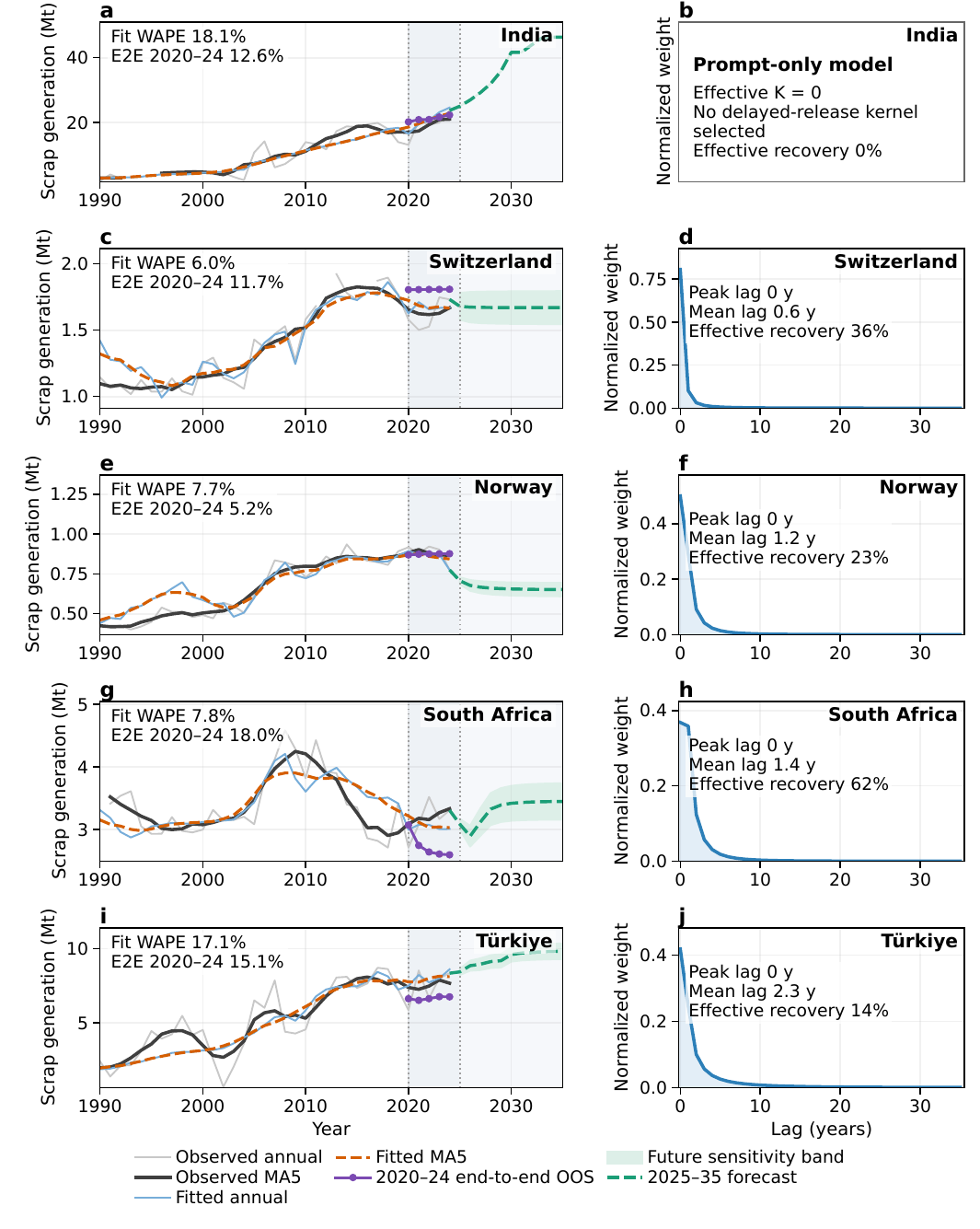}
    \caption{\textbf{Country-level fits and effective release responses (I).} India, Switzerland, Norway, South Africa, and T\"urkiye. Left panels compare historical observations and fits, 2020--2024 end-to-end predictions, and 2025--2035 projections. Right panels show normalized delayed response profiles and their summary statistics, or identify prompt-only models when no delayed component is selected.}
    \label{fig:S6}
\end{figure}

\begin{figure}[!htbp]
    \centering
    \includegraphics[width=\textwidth]{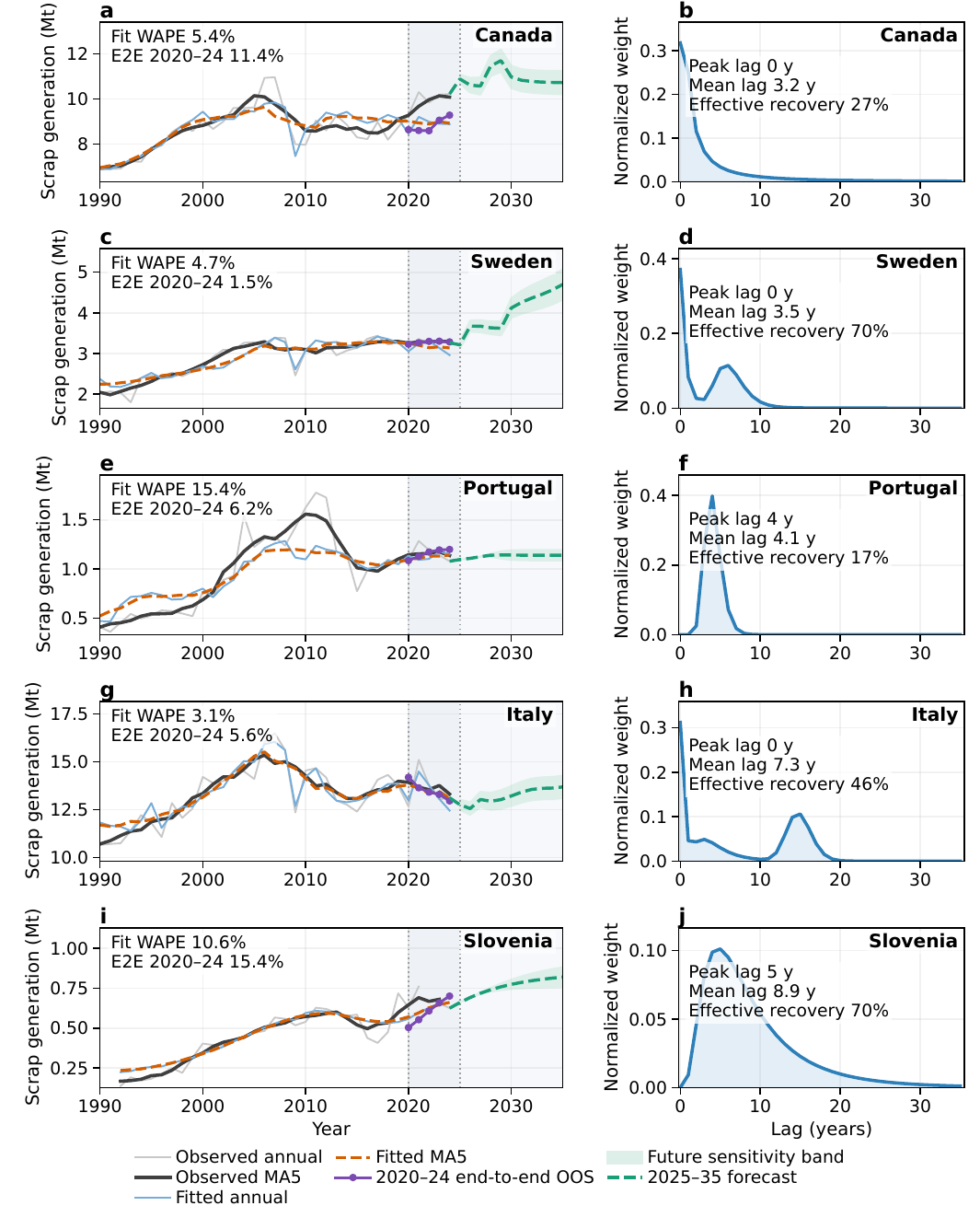}
    \caption{\textbf{Country-level fits and effective release responses (II).} Canada, Sweden, Portugal, Italy, and Slovenia. Plot conventions follow Supplementary Fig.~\ref{fig:S6}.}
    \label{fig:S7}
\end{figure}

\begin{figure}[!htbp]
    \centering
    \includegraphics[width=\textwidth]{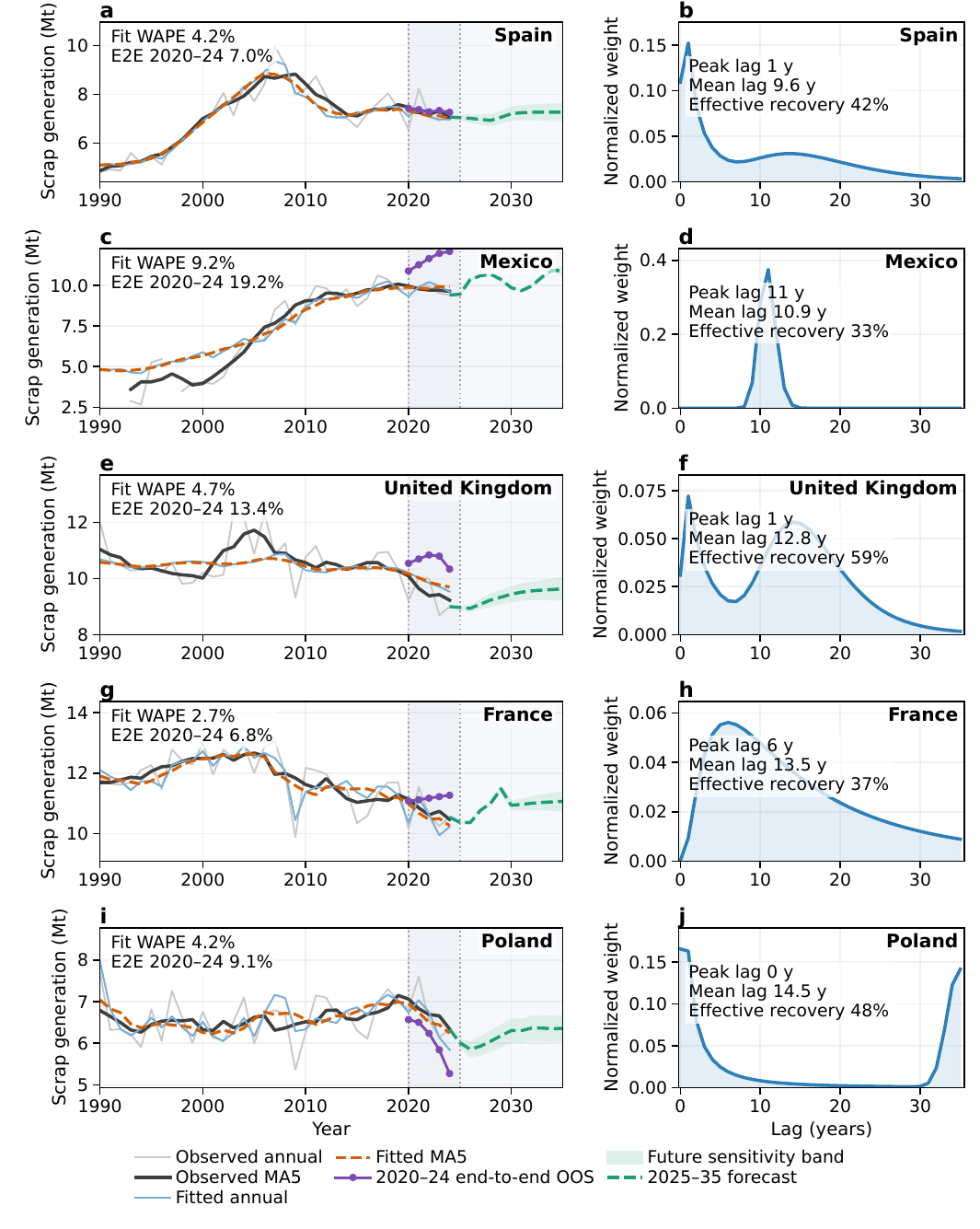}
    \caption{\textbf{Country-level fits and effective release responses (III).} Spain, Mexico, the United Kingdom, France, and Poland. Plot conventions follow Supplementary Fig.~\ref{fig:S6}.}
    \label{fig:S8}
\end{figure}

\begin{figure}[!htbp]
    \centering
    \includegraphics[width=\textwidth]{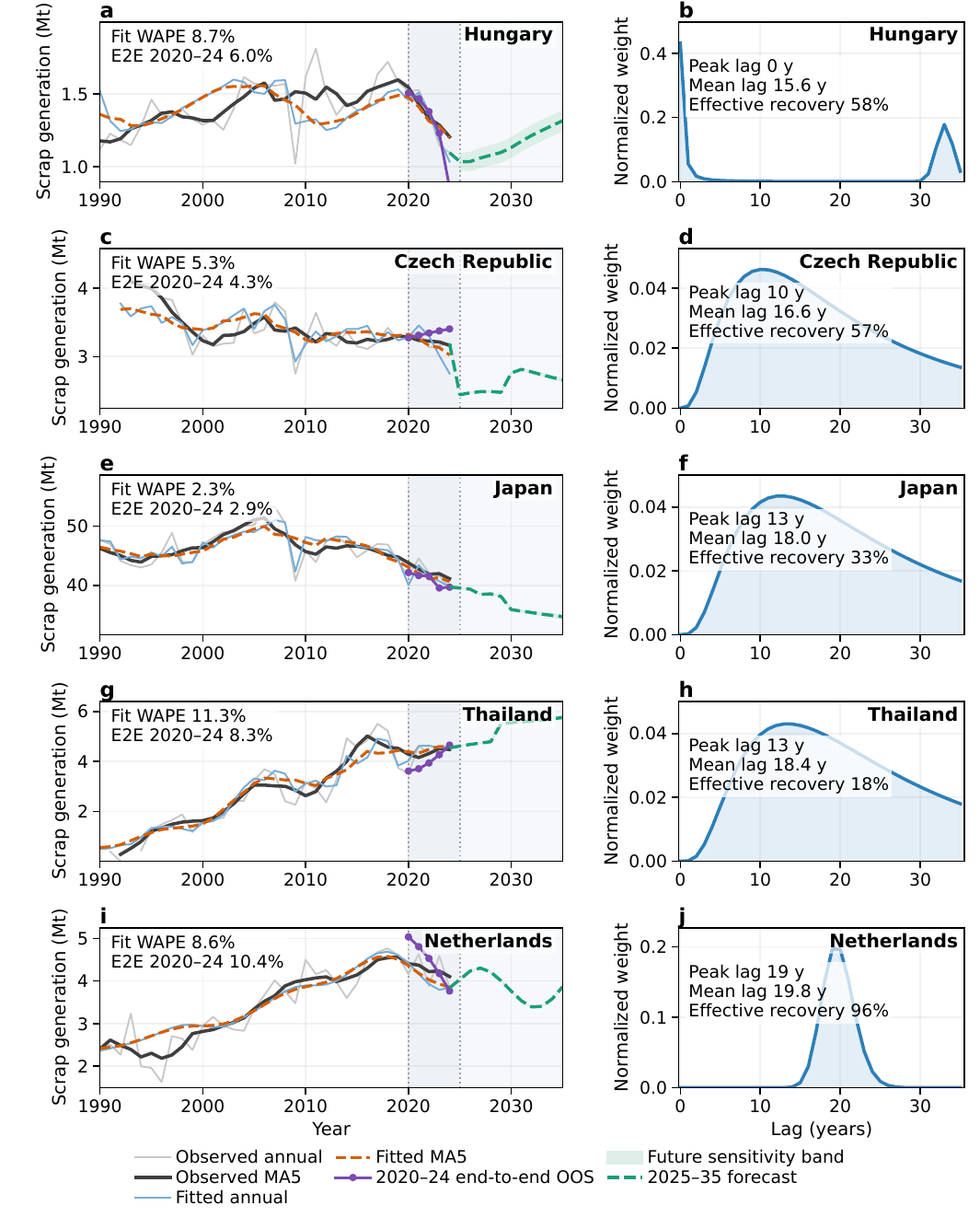}
    \caption{\textbf{Country-level fits and effective release responses (IV).} Hungary, Czech Republic, Japan, Thailand, and the Netherlands. Plot conventions follow Supplementary Fig.~\ref{fig:S6}.}
    \label{fig:S9}
\end{figure}

\begin{figure}[!htbp]
    \centering
    \includegraphics[width=\textwidth]{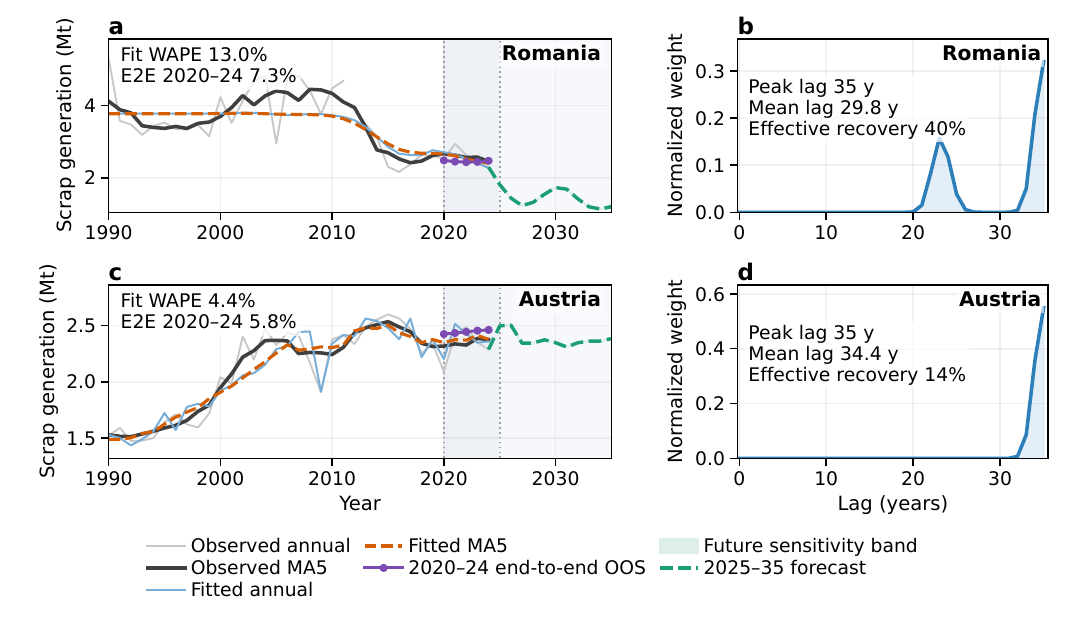}
    \caption{\textbf{Country-level fits and effective release responses (V).} Romania and Austria. Plot conventions follow Supplementary Fig.~\ref{fig:S6}.}
    \label{fig:S10}
\end{figure}

The fitted release responses vary across countries, reflecting differences in the temporal relationship between steel use and scrap generation. These kernels should be interpreted as empirical responses rather than physical product lifetime distributions. Supplementary Figs.~\ref{fig:S6}--\ref{fig:S10} extend the comparison to the remaining 22 countries in the applicability domain, including models in which scrap generation is explained entirely by the contemporaneous production term.

For countries with $\rho_i>0$, the displayed release profile is normalized as
\begin{equation}
p_i(\tau)=\frac{R_{i,\tau}}{\rho_i}.
\end{equation}
The normalized profile describes the timing of the delayed response, while $\rho_i$ determines its overall magnitude. No normalized profile is shown when $\rho_i=0$.

\section{Final refit and scrap generation projections}

Following the final validation, each country model is refitted using observations through 2024, with the selected effective number of modes as its initial complexity. Let $\widetilde G_{i,t}$ denote the scrap generation estimated by the refitted model, using observed inputs through 2024 and projected inputs thereafter. To ensure continuity between historical observations and future projections, we anchor the forecast to the reconstructed 2024 level:
\begin{equation}
\widehat G_{i,t}
=
\max\left[0,\;G_{i,2024}+\left(\widetilde G_{i,t}-\widetilde G_{i,2024}\right)\right].
\label{eq:si_anchor}
\end{equation}
This adjustment preserves the model's projected change from 2024 while eliminating any discrepancy between the reconstructed and fitted levels at the forecast origin, subject to nonnegativity. The sensitivity analysis varies future TSU entering the delayed release component by $\pm10\%$, holding historical TSU and the production component unchanged.

Future steel production follows the prescribed capacity pathway, with the latest capacity held constant when no further project changes are recorded. The underlying capacity chronology is shown in Supplementary Fig.~\ref{fig:S1}.

\section{Future scrap requirements and national balances}

Projected scrap requirements are estimated from EAF and BOF/Other production using route-specific scrap intensities. We estimate common nonnegative coefficients from the historical scrap use series constructed in Section~\ref{sec:historical_scrap} and route production through 2024, obtaining $\lambda_E=0.82986$ and $\lambda_B=0.21764$ tonnes of scrap per tonne of steel. To account for persistent differences across countries, these coefficients are adjusted using each country's recent scrap use:
\begin{equation}
s_i=
\frac{\sum_{t=2020}^{2024}S_{i,t}}
{\sum_{t=2020}^{2024}(\lambda_E Q^E_{i,t}+\lambda_B Q^B_{i,t})}.
\label{eq:si_scale}
\end{equation}
Both sums use the same valid country and year observations. Future scrap requirements are then
\begin{equation}
\widehat S_{i,t}
=s_i(\lambda_E\widehat Q^E_{i,t}+\lambda_B\widehat Q^B_{i,t}).
\label{eq:si_demand}
\end{equation}
Combining these requirements with projected scrap generation gives the national balance and domestic shortage:
\begin{equation}
\Delta_{i,t}=\widehat G_{i,t}-\widehat S_{i,t},
\qquad
g_{i,t}=-\Delta_{i,t}.
\label{eq:si_gap}
\end{equation}
A positive $g_{i,t}$ indicates a domestic shortage that must be met through net imports or additional domestic supply under the assumed material balance. These requirements represent production needs under the projected capacity pathway, not an equilibrium forecast of actual scrap consumption.

\section{Recovery and trade counterfactuals}

For countries with a projected shortage in 2035, we estimate the increase in the effective recovery rate required to close the gap through additional delayed scrap release alone. Let $D^{\mathrm{rel}}_{i,2035}$ denote the delayed component of projected generation, with the production component and forecast anchor held fixed. For $D^{\mathrm{rel}}_{i,2035}>0$, the required multiplier is
\begin{equation}
m_i^{\mathrm{req}}
=1+\frac{g_{i,2035}}{D^{\mathrm{rel}}_{i,2035}},
\qquad
\rho_i^{\mathrm{req}}=\rho_i m_i^{\mathrm{req}}.
\label{eq:si_recovery_req}
\end{equation}
The counterfactual limits the effective recovery rate to one and retains any shortage that remains. When the delayed component is zero, this adjustment cannot increase generation. Because $\rho_i$ is an empirical model parameter, the resulting change should not be interpreted as an achievable increase in physical recycling efficiency.

Separately, we evaluate the change in gross scrap imports implied by the projected bilateral trade allocation. For each importer $j$, the percentage change shown in Fig.~4c is
\begin{equation}
\delta I_j(2035)=100
\frac{I_j^{\mathrm{KL}}(2035)-I_j^0}{I_j^0},
\quad
I_j^0=\sum_{i\ne j}P_{ij},
\quad
I_j^{\mathrm{KL}}(2035)=\sum_{i\ne j}X_{ij,2035}.
\label{eq:si_import_change}
\end{equation}
Here $I_j^0$ is the average annual gross import volume during 2020--2024 and $I_j^{\mathrm{KL}}(2035)$ is the projected gross import volume, both including all represented trading partners. Unlike the domestic gap, gross imports can decrease even for countries facing a shortage, since imports and exports are jointly adjusted to satisfy the projected net balance. The recovery and trade counterfactuals therefore describe distinct responses to the same projected imbalance.

\section{Bilateral trade reallocation}
\label{sec:si_trade}

\subsection*{Historical network and modeled-country balances}

We construct the bilateral trade prior $P_{ij}$ from the mean annual BACI HS~7204 flow from exporter $i$ to importer $j$ over 2020--2024, measured in kt~\cite{GaulierZignago2010}. Country names are normalized and duplicate aliases combined before aggregation, and domestic flows are excluded. The resulting network contains the 26 countries in the validated forecasting domain, denoted by $\mathcal M$, and 196 individually represented external BACI entities, denoted by $\mathcal O$.

Only countries in $\mathcal M$ have forecast scrap generation $\widehat G_{i,t}$ and scrap-use requirements $\widehat S_{i,t}$. Their projected domestic gap sets the required net-import balance,
\begin{equation}
 g_{i,t}=\widehat S_{i,t}-\widehat G_{i,t}
 =\sum_{j\ne i}(X_{ji,t}-X_{ij,t}),
 \qquad i\in\mathcal M,
 \label{eq:si_model_balance}
\end{equation}
where $X_{ij,t}$ is the projected flow from exporter $i$ to importer $j$. Positive $g_{i,t}$ denotes a shortage requiring net imports. The 26 modeled balances are imposed exactly; neither gross imports nor gross exports are prescribed separately. Countries in $\mathcal O$ have no forecast net-import targets or other country-specific balance constraints.

\subsection*{Net-balance-constrained modified RAS}

For each year from 2025 to 2035, we determine the future trade matrix by minimizing the generalized Kullback--Leibler divergence from the historical network,
\begin{align}
 \min_{X_{ij,t}\geq0}\quad &
 \sum_{i\ne j}\left[
 X_{ij,t}\ln\left(\frac{X_{ij,t}}{P_{ij}^{\epsilon}}\right)
 -X_{ij,t}+P_{ij}^{\epsilon}\right],\\
 \mathrm{subject\ to}\quad &
 \sum_{j\ne i}(X_{ji,t}-X_{ij,t})=g_{i,t},
 \qquad i\in\mathcal M.
 \label{eq:si_trade_KL}
\end{align}
Here $P^{\epsilon}$ equals the observed prior on existing links, while previously absent off-diagonal links receive a small positive floor to permit reallocation. The floor-supported share of projected trade is recorded separately. Unlike conventional RAS with prescribed row and column totals~\cite{LahrDeMesnard2004,ChlebusKasapu2023}, this formulation constrains only their difference, allowing each country to import and export simultaneously.

The optimization is implemented by cyclically adjusting the export row and import column of each modeled country. For the current matrix, let $I_i=\sum_{j\ne i}X_{ji,t}$ and $E_i=\sum_{j\ne i}X_{ij,t}$. Multiplying the export row of country $i$ by $a_i>0$ and dividing its import column by the same factor changes its net imports to $I_i/a_i-a_iE_i$. Requiring this quantity to equal $g_{i,t}$ gives
\begin{equation}
 E_i a_i^2+g_{i,t}a_i-I_i=0,
 \qquad
 a_i=\frac{\sqrt{g_{i,t}^2+4I_iE_i}-g_{i,t}}{2E_i}>0.
 \label{eq:si_ras_quadratic}
\end{equation}
The positive root is used to update $X_{ij,t}\leftarrow a_iX_{ij,t}$ and $X_{ji,t}\leftarrow X_{ji,t}/a_i$ for all $j\ne i$. Because updating one country can change the balance of another, the 26 modeled countries are revisited until all their net-import residuals meet the convergence tolerance. External countries are never selected for these balancing updates.

Equivalently, the solution has the form $X_{ij,t}=P_{ij}^{\epsilon}\exp(\phi_i-\phi_j)$, with $\phi_j=0$ for $j\in\mathcal O$. Thus, external-to-external flows retain their effective historical prior, whereas flows involving modeled countries can change. The external net balances emerge from these bilateral adjustments, and their aggregate automatically offsets the modeled-country total because every export is also an import. No external balance targets, sign restrictions, separate external optimization, or rest-of-world closure are required. This is a minimum-change allocation conditional on the modeled gaps, not a forecast of external scrap availability.

\subsection*{Numerical checks and scope of the trade figures}

All 11 projected years converged in the 2020--2024-prior implementation. The modeled-country net-import constraints were reproduced to within $3.4\times10^{-6}$~kt, with agreement checks using reverse update order and an independent numerical solver. The flow table retains all historically observed links and floor-supported links exceeding $10^{-5}$~kt; smaller artificial-support flows remain in the numerical checks. These tests establish numerical consistency, not the predictive accuracy of future trade.

Main Fig.~4b reports gross imports to selected modeled countries from all represented exporters and the volume of projected imports from exporters with available copper estimates. Main Fig.~4c compares all-partner gross imports in 2035 with the 2020--2024 historical mean. Main Fig.~4d displays only flows whose exporter and importer both belong to $\mathcal M$, extracted from the full solution for legibility. External countries influence these flows through their existing trade links but are not constrained by modeled scrap balances. The allocation does not resolve prices, transport costs, policy changes, or the physical feasibility of additional external exports.

\section{Copper-quality anchors and importer exposure}

The quality module assigns literature-based Cu proxies to nine exporters using the median values reported by Panasiuk \emph{et al.}~\cite{Panasiuk2022}, with Daigo \emph{et al.}~\cite{Daigo2017} providing additional context for Japanese steel impurities. These estimates are based on Cu measurements in recycled steel rather than directly observed compositions of exported scrap. The Western European estimate of 0.29 wt.\% is assigned to the Netherlands, Germany, Belgium, France, and the United Kingdom, reflecting the regional recycling cluster identified in the source study. No Cu value is assigned to other exporters without a specified proxy, regardless of whether they belong to the modeled or external country set.

\begin{table}[!htbp]
\centering
\caption{Exporter Cu proxy values used in the trade-quality analysis. The five Western European exporters share a regional estimate rather than independent national measurements.}
\label{tab:cuanchors}
\begin{tabular}{lr}
\toprule
Exporter & Cu proxy (wt.\%) \\
\midrule
China & 0.08 \\
Vietnam & 0.09 \\
Ukraine & 0.17 \\
Japan & 0.32 \\
Netherlands & 0.29 \\
Germany & 0.29 \\
Belgium & 0.29 \\
France & 0.29 \\
United Kingdom & 0.29 \\
\bottomrule
\end{tabular}
\end{table}

For importer $j$ in year $t$, the flow-weighted Cu proxy among imports from characterized exporters is
\begin{equation}
Cu^{\mathrm{in}}_{j,t}
=
\frac{\sum_{i\in\mathcal K}X_{ij,t}Cu_i}
{\sum_{i\in\mathcal K}X_{ij,t}},
\label{eq:si_cu}
\end{equation}
where $\mathcal K$ contains exporters with assigned Cu proxies, including modeled and external countries. The coverage fraction is
\begin{equation}
f_{j,t}
=
\frac{\sum_{i\in\mathcal K}X_{ij,t}}
{\sum_{i\ne j}X_{ij,t}}.
\end{equation}
The weighted mean is defined only when the characterized import volume is positive. It provides an indicative measure of Cu exposure for the covered imports, rather than a direct estimate of shipment composition, total imported scrap quality, or the Cu content of steel produced by the importer. The Cu proxies remain constant over the projection period, while bilateral trade flows are updated annually. Cu quality does not enter the trade optimization.

\section{Interpretation of uncertainty and model scope}

The framework distinguishes uncertainty in historical reconstruction, backtest performance, and future scenarios. Provenance and mass accounting checks document limitations in the historical data. Conditional backtests evaluate the scrap release relationship using realized production and reconstructed true steel use (TSU); end-to-end backtests also evaluate the production and TSU forecasting rules given the observed capacity history. Future generation bands reflect only a $\pm10\%$ change in projected TSU within the delayed release term, with other inputs fixed. They are sensitivity ranges, not confidence or prediction intervals.

The scrap generation series is inferred from aggregate steel accounts rather than independently measured. Changes in inventories and differences between steelmaking, foundry, and customs coverage remain unresolved. The fitted release kernel is an effective response over a maximum lag of 35 years and may capture variation in product lifetimes, collection, reuse, and market absorption.

The forecasting domain comprises 26 countries selected using their final 2020 to 2024 conditional and end-to-end errors. Its pooled WAPE therefore describes performance within this selected group, not the wider set of countries. The modified RAS constrains only these countries' net import balances; external balances emerge from the bilateral allocation without an external supply forecast. Global trade balance is a mathematical property of the allocation, not evidence that the projected trade is physically or economically feasible.

\clearpage
\bibliographystyle{unsrtnat}
\bibliography{refer}
\end{document}